\documentclass[11pt]{article}
\usepackage[T1]{fontenc}
\usepackage[utf8]{inputenc}
\usepackage[a4paper,hmargin=26mm,vmargin=25mm]{geometry}
\usepackage{amsmath,amssymb,amsthm,mathtools,mathptmx}
\DeclareSymbolFont{cmcal}{OMS}{cmsy}{m}{n}
\DeclareSymbolFontAlphabet{\mathcal}{cmcal}
\usepackage{authblk,microtype,enumitem,needspace,booktabs}
\usepackage{xcolor,titlesec}
\usepackage[skins,breakable]{tcolorbox}
\usepackage[hypertexnames=false,colorlinks=true,linkcolor=blue,
  citecolor=blue,urlcolor=blue,bookmarksdepth=2]{hyperref}
\hypersetup{pdftitle={Second-order entanglement-assisted classical capacity},
  pdfauthor={Kun Fang and Zhiwei Song}}
\usepackage[capitalise,noabbrev,nameinlink]{cleveref}
\usepackage{etoolbox}
\makeatletter
\patchcmd{\l@section}{1.0em}{.51em}{}{}
\makeatother
\allowdisplaybreaks[1]
\setlist[itemize]{leftmargin=1.55em,topsep=4pt,itemsep=2pt,parsep=0pt}
\setlist[enumerate]{topsep=4pt,itemsep=2pt,parsep=0pt}
\definecolor{sectionrule}{HTML}{B9A6C4}
\titleformat{\section}[hang]
  {\normalfont\large\bfseries}{\thesection.}{0.72em}{}
  [\vspace{2pt}\color{sectionrule}\titlerule]
\titleformat{\subsection}[hang]
  {\normalfont\normalsize\bfseries}{\thesubsection.}{0.68em}{}
\titlespacing*{\section}{0pt}{3.8ex plus 1ex minus .5ex}{1.8ex plus .3ex}
\titlespacing*{\subsection}{0pt}{2.85ex plus .6ex minus .4ex}{1.2ex plus .2ex}

\newtheoremstyle{paperstyle}
  {10pt plus 2pt minus 2pt}{8pt plus 2pt minus 1pt}
  {\itshape}{}{\bfseries}{.}{.6em}{}
\theoremstyle{paperstyle}
\newtheorem{boxtheorem}{Theorem}[section]
\newtheorem{boxproposition}[boxtheorem]{Proposition}
\newtheorem{boxlemma}[boxtheorem]{Lemma}
\theoremstyle{plain}
\definecolor{thmframe}{HTML}{563A6E}
\definecolor{thmback}{HTML}{F0EAF5}
\definecolor{propframe}{HTML}{293F73}
\definecolor{propback}{HTML}{E9EEF8}
\definecolor{lemmaframe}{HTML}{4C7185}
\definecolor{lemmaback}{HTML}{EEF4F7}
\tcbset{paperbox/.style={enhanced jigsaw,breakable=false,arc=1.15mm,
  outer arc=1.15mm,boxsep=0pt,left=3.05mm,right=3.05mm,
  top=2.05mm,bottom=2.05mm,before skip=11pt plus 2pt minus 2pt,
  after skip=11pt plus 2pt minus 2pt,coltext=black,parbox=false}}
\tcolorboxenvironment{boxtheorem}{paperbox,colframe=thmframe,
  colback=thmback,boxrule=1pt,leftrule=3.5pt}
\tcolorboxenvironment{boxproposition}{paperbox,colframe=propframe,
  colback=propback,boxrule=.88pt,leftrule=3.1pt}
\tcolorboxenvironment{boxlemma}{paperbox,colframe=lemmaframe,
  colback=lemmaback,boxrule=.77pt,leftrule=2.6pt}

\providecommand{\eps}{\varepsilon}
\newcommand{\N}{{\mathcal N}}
\newcommand{\M}{{\mathcal M}}
\newcommand{\cD}{\mathcal D}
\newcommand{\cA}{\mathcal A}
\newcommand{\Mea}{M^*_{\mathrm{ea}}}
\newcommand{\Cea}{C_{\mathrm{ea}}}
\newcommand{\ket}[1]{\lvert #1\rangle}
\newcommand{\bra}[1]{\langle #1\rvert}
\DeclareMathOperator{\Tr}{Tr}
\DeclareMathOperator{\supp}{supp}
\DeclareMathOperator{\ran}{ran}
\DeclareMathOperator{\id}{id}
\DeclareMathOperator{\Var}{Var}
\DeclareMathOperator{\Cov}{Cov}
\newcommand{\arxiv}[1]{\href{https://arxiv.org/abs/#1}{arXiv:#1}}

\title{\LARGE\textbf{Second-order entanglement-assisted classical capacity}}
\author[1]{Kun Fang\thanks{\href{mailto:kunfang@cuhk.edu.cn}{kunfang@cuhk.edu.cn}}}
\author[1]{Zhiwei Song\thanks{\href{mailto:zhiweisong@cuhk.edu.cn}{zhiweisong@cuhk.edu.cn}}}
\affil[1]{\small{School of Data Science, The Chinese University of Hong Kong, Shenzhen,
Guangdong, 518172, China}}
\date{\today}

\begin{document}
\maketitle
\vspace*{-5pt}

\begin{abstract}
We prove the second-order formula conjectured by Datta, Tomamichel and
Wilde for entanglement-assisted classical communication over
finite-dimensional memoryless quantum channels. For $n$ uses and a fixed
error probability $\eps\in(0,1)$, we determine the logarithm of the
maximum number of messages up to $O(\ln n)$. It suffices to maximize
the Gaussian approximation over all single-use inputs.
Capacity-achieving inputs determine the terms of order $n$ and $\sqrt n$.
When the input varies with $n$, a larger variance can outweigh a small
loss in mutual information, yielding a gain of order $n^{1/3}$.
This requires $\eps>1/2$ and zero mutual information variance at every
capacity-achieving input. We characterize exactly when this gain occurs
and derive its coefficient. For exotic classical channels and a
quantum channel with a noiseless qubit subspace, the
logarithmic correction is $\tfrac14\ln n$ at $\eps=1/2$ and
$\tfrac13\ln n$ for $\eps>1/2$. For a class of covariant channels, it
vanishes if the output reveals the information density exactly and
equals $\tfrac12\ln n$ otherwise.
\end{abstract}

{\small\tableofcontents}
\clearpage

\section{Introduction}\label{sec:1}

The entanglement-assisted classical capacity of a quantum channel
quantifies the optimal rate of reliable classical communication with
unlimited prior entanglement. Bennett, Shor, Smolin and
\mbox{Thapliyal}~\cite{BSST02} showed that this capacity equals the maximum
mutual information over \mbox{inputs} to a single use of the channel. At a
finite blocklength, the number of messages that can be transmitted also
depends on the tolerated error probability.

For a memoryless quantum channel $\N$ from $A$ to $B$, let
$\Mea(n,\varepsilon)$ denote the largest number of equiprobable
messages that can be sent over $n$ uses with prior entanglement, no
feedback and average error at most $\varepsilon$. We fix
$\varepsilon\in(0,1)$, assume all systems are finite dimensional and
use natural logarithms.

For a density operator $\rho$ in the state space $\cD(A)$, let
$\phi^\rho_{RA}$ be a pure state with marginal $\rho$ on $A$ and
reference system $R$ isomorphic to $A$. Write
$\omega^\rho_{RB}:=(\id_R\otimes\N)(\phi^\rho_{RA})$, where $\id_R$
is the identity channel on $R$. The mutual information and its variance are
\begin{equation}
 I(\rho,\N):=D(\omega^\rho_{RB}\Vert\omega^\rho_R\otimes\omega^\rho_B),
 \qquad
 V(\rho,\N):=V(\omega^\rho_{RB}\Vert\omega^\rho_R\otimes\omega^\rho_B),
 \label{eq:1}
\end{equation}
where $\omega^\rho_R$ and $\omega^\rho_B$ are the marginals of
$\omega^\rho_{RB}$. For states with $\supp\sigma\subseteq\supp\omega$,
the relative entropy and its variance are
\begin{equation}
 D(\sigma\Vert\omega):=\Tr\sigma(\ln\sigma-\ln\omega),\qquad
 V(\sigma\Vert\omega):=\Tr\sigma\bigl(\ln\sigma-\ln\omega-D(\sigma\Vert\omega)I\bigr)^2 .
 \label{eq:2}
\end{equation}
Here $I$ denotes the identity operator. We evaluate logarithms on the
respective supports and extend them by zero on the kernels.

Let $\Phi$ denote the cumulative distribution function of a standard
normal random variable and $\Phi^{-1}$ its quantile function. Datta,
Tomamichel and Wilde~\cite[Theorem~3]{DTW16} obtained an achievable
second-order rate by maximizing the Gaussian approximation
$nI(\rho,\N)+\sqrt{nV(\rho,\N)}\,\Phi^{-1}(\varepsilon)$ over
capacity-achieving inputs. They proved the matching converse for
covariant channels and conjectured that it holds in general.

The converse bound of Matthews and Wehner~\cite{MW14} allows inputs
entangled across all $n$ uses, so a Gaussian approximation for
independent copies does not directly apply. Even for product inputs,
a small loss in mutual information can improve the Gaussian
approximation. For some classical channels the gain is of order
$n^{1/3}$ when $\varepsilon>1/2$~\cite{PPV10,Pol10}. This motivates
two questions.

\begin{tcolorbox}[paperbox,colframe=lemmaframe,colback=lemmaback,
  boxrule=.88pt,leftrule=3.1pt]
\begin{enumerate}[label=\textbf{(Q\arabic*)},leftmargin=2.5em,
  labelsep=.5em,topsep=0pt,partopsep=0pt,itemsep=4pt,parsep=0pt]
\item \textbf{Finite-blocklength optimization.}
Does maximizing the Gaussian approximation over all single-use inputs
determine $\ln\Mea(n,\varepsilon)$ up to $O(\ln n)$?
\item \textbf{Beyond dispersion.}
When does the correction to the second-order formula exceed logarithmic
order, and how large can it be?
\end{enumerate}
\end{tcolorbox}

In this work, we answer both questions. Our first result allows the
optimizing input to depend on $n$ and holds for every finite-dimensional
quantum channel.

\begin{boxtheorem}[Optimization at the given blocklength]\label{res:1.1}
For every fixed $\varepsilon\in(0,1)$,
\begin{equation}
 \ln\Mea(n,\varepsilon)=
 \max_{\rho\in\cD(A)}
 \left\{nI(\rho,\N)+\sqrt{nV(\rho,\N)}\,\Phi^{-1}(\varepsilon)\right\}
 +O(\ln n).
 \label{eq:3}
\end{equation}
The same result holds for no-signalling assistance and for the
Matthews--Wehner bound.
\end{boxtheorem}

No-signalling assistance allows the sender and receiver to use a
bipartite channel for which each party's output marginal is independent
of the other party's input. This model includes entanglement-assisted
communication. The Matthews--Wehner bound applies to both models.

The key step is a uniform quantile estimate (Proposition~\ref{res:3.1}).
We relate all three quantities to a common spectral tail optimized over
symmetric vectors on $n$ sites. A product vector attains the optimal
threshold up to $O(\ln n)$, even as the variance tends to zero.

To answer (Q2), we evaluate the maximum in \eqref{eq:3} as $n\to\infty$.
Consider an orthogonal decomposition $A=\bigoplus_i A_i$ with projections
$P_i$ such that $\N(\rho)=\N(\sum_i P_i\rho P_i)$ for every input $\rho$.
Restricting \eqref{eq:3} to block-diagonal states
$\bigoplus_i p_i\rho_i$, with probabilities $p_i$ and states
$\rho_i\in\cD(A_i)$, then changes the maximum by at most $O(\ln n)$.
We repeat this decomposition until no block can be split further in
this way. We call the resulting $A_i$ the \emph{irreducible input blocks}.

\begin{boxtheorem}[Expansion through order $n^{1/3}$]\label{res:1.2}
Let $\Cea(\N):=\max_{\rho\in\cD(A)}I(\rho,\N)$ and let $\cA$ be the set
of inputs attaining this maximum. Write $V_-$ and $V_+$
for the minimum and maximum of $V(\rho,\N)$ over $\cA$, respectively.
Set $V_\varepsilon=V_-$ for $\varepsilon\le 1/2$ and
$V_\varepsilon=V_+$ for $\varepsilon>1/2$. Then for every fixed
$\varepsilon\in(0,1)$,
\begin{equation}
 \ln\Mea(n,\varepsilon)=n\Cea(\N)+\sqrt{nV_\varepsilon}\,\Phi^{-1}(\varepsilon)
 +\Gamma_\varepsilon n^{1/3}+O(\ln n).
 \label{eq:4}
\end{equation}
The same expansion holds for no-signalling assistance and for the
Matthews--Wehner bound. The common coefficient $\Gamma_\varepsilon$ is
nonnegative and vanishes unless $\varepsilon>1/2$ and $V_+=0$.

Suppose $\varepsilon>1/2$ and $V_+=0$. Let $\sigma:=\N(\rho_*)$ for
any $\rho_*\in\cA$. Then $\Gamma_\varepsilon$ is given by~\eqref{eq:79}
and is strictly positive if and only if some state $\rho$ supported on
a single irreducible input block satisfies
\begin{equation}
 D(\omega^\rho_{RB}\Vert\omega^\rho_R\otimes\sigma)=\Cea(\N),
 \qquad V(\omega^\rho_{RB}\Vert\omega^\rho_R\otimes\sigma)>0 .
 \label{eq:5}
\end{equation}
\end{boxtheorem}

Theorem~\ref{res:1.1} optimizes both terms in \eqref{eq:3} jointly for
each $n$. A small loss in mutual information may be offset by a smaller
variance for $\varepsilon<1/2$ or a larger variance for
$\varepsilon>1/2$. At $\varepsilon=1/2$, only the mutual information
matters. Theorem~\ref{res:1.2} evaluates this maximum as $n\to\infty$
with coefficients independent of $n$. Both formulas have an $O(\ln n)$
remainder.

Maximizing the mutual information first and then optimizing the variance
over $\cA$ gives exactly the first two terms in \eqref{eq:4}. The gain
from allowing the input in \eqref{eq:3} to depend on $n$ is therefore
$\Gamma_\varepsilon n^{1/3}+O(\ln n)$. Since $n^{1/3}=o(\sqrt n)$,
Theorem~\ref{res:1.2} establishes the second-order conjecture of Datta,
Tomamichel and Wilde~\cite[Conjecture~5]{DTW16}.

Suppose now that $\varepsilon>1/2$ and $V_+=0$. Every input in $\cA$
gives $n\Cea(\N)$ in \eqref{eq:3} and induces the same output $\sigma$
(Section~\ref{sec:6}). If $\rho$ satisfies \eqref{eq:5}, then
$\N(\rho)\ne\sigma$, since otherwise $\rho$ would attain capacity
with positive variance. For any block-diagonal capacity-achieving input
$\bar\rho$, the variance is the weighted average of the block variances
relative to $\sigma$ (Section~\ref{sec:7}). Since $V_+=0$, $\bar\rho$
assigns zero weight to the block containing $\rho$. Passing from $\bar\rho$ to
$(1-t)\bar\rho+t\rho$ increases the variance to first order in $t$
at a quadratic cost in mutual information. Balancing the gain of order
$\sqrt{nt}$ against the loss of order $nt^2$ gives $t$ of order
$n^{-1/3}$. For example, the flagged qubit channel in
Proposition~\ref{res:9.2} attains capacity on its noiseless subspace.
Using the other block with probability of order $n^{-1/3}$ improves
the Gaussian approximation by order $n^{1/3}$.

For several classes of channels we also determine the coefficient of
$\ln n$ and obtain a bounded remainder.
\begin{itemize}[leftmargin=1.45em,itemsep=2pt,topsep=4pt,parsep=0pt]
\item \textbf{Zero dispersion.} If $V_-=0$ and $\varepsilon<1/2$, then
$\ln\Mea(n,\varepsilon)=n\Cea(\N)+O(1)$. This holds for all
$\varepsilon\in(0,1)$ if no irreducible input block admits a state
satisfying \eqref{eq:5} (Proposition~\ref{res:8.1}).
\item \textbf{Exotic channels.} For classical channels with zero
variance at every capacity-achieving input and a letter satisfying
\eqref{eq:5}, the logarithmic term is $\tfrac14\ln n$ at
$\varepsilon=1/2$ and $\tfrac13\ln n$ for $\varepsilon>1/2$
(Theorem~\ref{res:9.1}). The flagged qubit channel exhibits both
corrections (Proposition~\ref{res:9.2}).
\item \textbf{Covariant channels.} Suppose the input representation is
irreducible and the normalized Choi state commutes with the product of its
marginals. The logarithmic term vanishes if a measurement on the output
alone determines the information density exactly. Otherwise it is
$\tfrac12\ln n$ (Theorem~\ref{res:10.1}).
\end{itemize}

\noindent\textbf{Organization.} Section~\ref{sec:2} collects the preliminaries.
Section~\ref{sec:3} reduces Theorem~\ref{res:1.1} to a uniform quantile
estimate using the coding bounds proved in Appendix~\ref{sec:A}.
Sections~\ref{sec:4} and~\ref{sec:5} establish this estimate.
Sections~\ref{sec:6} and~\ref{sec:7} analyze the optimizing inputs and
prove Theorem~\ref{res:1.2}. Sections~\ref{sec:8}--\ref{sec:10} determine
when a bounded remainder suffices and derive the logarithmic terms for
the channel classes above. Section~\ref{sec:11} discusses the remaining
open problem.

\Needspace{7\baselineskip}
\section{Preliminaries}\label{sec:2}

\subsection{Notation and entropic quantities}\label{sec:2.1}

We identify each quantum system $A$ with a finite-dimensional Hilbert space
and write $|A|:=\dim A$, $AB:=A\otimes B$ and $A^n:=A^{\otimes n}$.
We write $R\simeq A$ if $|R|=|A|$. Let $\mathcal B(A)$ and $\cD(A)$
denote the linear operators and density operators on $A$, respectively.
For $X\in\mathcal B(A)$, we write $X^\dagger$ for its adjoint and
$X^{\mathrm T}$ for its transpose in a fixed orthonormal basis.
We write $X\ge 0$ for positive semidefiniteness and $X>0$ for positive
definiteness. A state is faithful if it is positive definite.
We use $\|\cdot\|$ for the Hilbert space norm and $\|\cdot\|_p$ for
the Schatten $p$-norm, with $\|\cdot\|_\infty$ denoting the operator norm.

We identify a unit vector $\ket{v}$ with the pure state $\ket{v}\bra{v}$
when the meaning is clear. For a state $\rho_{AB}$, its marginal on $A$
is $\rho_A:=\Tr_B\rho_{AB}$, where $\Tr_B$ denotes the partial trace over $B$.
We suppress identity operators on systems on which an operator acts trivially.
For a Hermitian operator $H$ and a Borel set $J\subseteq\mathbb R$, let
$\mathbf 1_J(H)$ denote the spectral projection of $H$ onto $J$.
We write $\Pr_v\{H\in J\}:=\bra{v}\mathbf 1_J(H)\ket{v}$ for the probability
of obtaining an outcome in $J$ when measuring $H$ in the state $\ket{v}$.

For $X\ge 0$, let $\supp X$ denote the orthogonal complement of its kernel.
We write $S(X):=-\Tr X\ln X$ with $0\ln 0=0$, which for a state is the
von Neumann entropy. We use the relative entropy and variance in~\eqref{eq:2}
and set $D(\sigma\Vert\omega)=+\infty$ if $\supp\sigma\nsubseteq\supp\omega$.
For the state $\omega^\rho_{RB}$ in~\eqref{eq:1}, the support condition
holds automatically. Any two purifications of $\rho$ on the same reference
system are related by a unitary on $R$. Hence both $I(\rho,\N)$ and
$V(\rho,\N)$ are independent of the choice of purification.

In the estimates below, $c$ and $K$ denote positive constants independent
of the blocklength. Their values may change from line to line.
We indicate dependence on parameters by subscripts when needed.

\subsection{Quantum channels and coding models}\label{sec:2.2}

\noindent\textbf{Quantum channels.}\quad
Let $\operatorname{CPTP}(A:B)$ denote the completely positive
trace-preserving linear maps from $\mathcal B(A)$ to $\mathcal B(B)$.
We write $\N^\dagger$ for the Hilbert--Schmidt adjoint of a channel
$\N\in\operatorname{CPTP}(A:B)$. Fix $R\simeq A$ and corresponding
orthonormal bases on $R$ and $A$. The unnormalized maximally entangled
vector and the Choi matrix of $\N$ are
\begin{equation}\label{eq:6}
 \ket{\Gamma}_{RA}:=\sum_{k=1}^{|A|}\ket{k}_R\ket{k}_A,
 \qquad\qquad
 J_{\N}:=(\id_R\otimes\N)(\ket{\Gamma}\bra{\Gamma}_{RA}).
\end{equation}
For the canonical purification
$\ket{\phi^\rho}_{RA}=(I_R\otimes\sqrt{\rho})\ket{\Gamma}_{RA}$,
the reference marginal is $\omega^\rho_R=\rho^{\mathrm T}$ and the
joint output state in~\eqref{eq:1} is
\begin{equation}\label{eq:7}
 \omega^\rho_{RB}
 =(\sqrt{\rho^{\mathrm T}}\otimes I_B)J_{\N}
  (\sqrt{\rho^{\mathrm T}}\otimes I_B).
\end{equation}
In particular, the maximally mixed input $I_A/|A|$ gives the normalized
Choi state $J_{\N}/|A|$.

\paragraph{Entanglement-assisted communication.}
An entanglement-assisted code for $M$ equiprobable messages over $n$ uses
of $\N$ consists of a shared state $\eta_{A_0B_0}$, encoding channels
$\mathcal E_m\in\operatorname{CPTP}(A_0:A^n)$ and a measurement
$(\Lambda_m)_{m=1}^M$ on $B^nB_0$, where $\Lambda_m\ge 0$ and
$\sum_m\Lambda_m=I_{B^nB_0}$. For message $m$, the sender applies
$\mathcal E_m$ to $A_0$ and transmits the resulting state through
$\N^{\otimes n}$. The receiver measures $B^nB_0$ to recover $m$.
Optimizing the average success probability over all such codes with
arbitrary finite-dimensional shared entanglement gives
\begin{equation}\label{eq:8}
 p_{\mathrm{ea}}(n,M)
 :=\sup_{\eta,(\mathcal E_m),(\Lambda_m)}
 \frac{1}{M}\sum_{m=1}^M\Tr\Lambda_m
 \bigl((\N^{\otimes n}\circ\mathcal E_m)\otimes\id_{B_0}\bigr)(\eta_{A_0B_0}).
\end{equation}
A shared uniformly random permutation of the message labels equalizes the
individual error probabilities without changing their average. Thus average
and maximal error give the same $\Mea(n,\varepsilon)$.

\paragraph{No-signalling assistance.}
The sender and receiver may use a bipartite channel with inputs given by
the message and $B^n$, respectively, and outputs given by $A^n$ and the
decoded message. The no-signalling conditions require that the marginal
on $A^n$ be independent of the receiver's input and that the receiver's
marginal be independent of the message. Connecting $A^n$ to $B^n$ through
$\N^{\otimes n}$ gives the communication protocol. We denote its optimal
average success probability by $p_{\mathrm{ns}}(n,M)$ and the largest
message size at average error at most $\varepsilon$ by
$M_{\mathrm{ns}}^*(n,\varepsilon)$.

\paragraph{Matthews--Wehner bound.}
For real $M\ge 1$, the Matthews--Wehner converse bound~\cite{MW14} on the
success probability is given by the semidefinite program
\begin{equation}\label{eq:9}
 p_{\mathrm{MW}}(n,M)
 :=\max_{\tau,F}\bigl\{\Tr J_{\N}^{\otimes n}F:
 \tau\in\cD(R^n),\ 0\le F\le\tau\otimes I_{B^n},\
 \Tr_{R^n}F\le I_{B^n}/M\bigr\}.
\end{equation}
Here $F$ acts on $R^nB^n$. We set
$M_{\mathrm{MW}}^*(n,\varepsilon):=\sup\{M\ge 1:p_{\mathrm{MW}}(n,M)\ge 1-\varepsilon\}$.
For integer $M$, replacing the last inequality in~\eqref{eq:9} by equality
gives $p_{\mathrm{ns}}(n,M)$~\cite{WXD18}. Since every entanglement-assisted
code satisfies the no-signalling conditions,
\begin{equation}\label{eq:10}
 p_{\mathrm{ea}}(n,M)\le p_{\mathrm{ns}}(n,M)\le p_{\mathrm{MW}}(n,M),
 \qquad\qquad
 \Mea(n,\varepsilon)\le M_{\mathrm{ns}}^*(n,\varepsilon)
 \le M_{\mathrm{MW}}^*(n,\varepsilon).
\end{equation}
We give the reduction to the semidefinite program in Appendix~\ref{sec:A}.
For one-shot bounds comparing these success probabilities in the reverse
direction, see~\cite[Propositions~8 and~15]{OB25}.

\Needspace{7\baselineskip}
\section{A spectral problem on a symmetric subspace}\label{sec:3}

We prove Theorem~\ref{res:1.1} by bounding all three success probabilities
in~\eqref{eq:10} in terms of the same spectral tail. The optimization
defining this tail ranges over symmetric vectors on $n$ sites. The key
step is to locate its $(1-\varepsilon)$ threshold by optimizing over a
single site, uniformly even when the variance approaches zero.

\subsection{The uniform quantile estimate}\label{sec:3.1}

Let $\mathcal H=\bigotimes_{j=1}^q X_j$ and let $\mathcal S$ be a nonzero
subspace of $\mathcal H$. Write $\mathbb S(\mathcal S)$ for its unit
sphere and $P_{\mathcal S}$ for the orthogonal projection onto $\mathcal S$.
For a permutation $\pi$ in the symmetric group $\mathfrak S_n$, let $P_\pi$
permute the $n$ tensor factors. The symmetric power
$\operatorname{Sym}^n(\mathcal S)$ consists of all vectors in
$\mathcal S^{\otimes n}$ invariant under every $P_\pi$.
For $v\in\mathbb S(\mathcal S)$ and $\Psi\in\mathbb S(\mathcal S^{\otimes n})$,
let $v_{X_j}$ and $\Psi_{X_j^n}$ denote their marginals on $X_j$ and
$X_j^n$, respectively. For real coefficients $c_1,\ldots,c_q$, define
\begin{equation}\label{eq:11}
\begin{aligned}
 &h(v)=-\sum_j c_j\ln v_{X_j},\qquad
 f(v)=\sum_j c_j S(v_{X_j})=\bra{v}h(v)\ket{v},\qquad
 w(v)=\|(h(v)-f(v)I)v\|^2,\\
 &\mathcal F_n=\max_{v\in\mathbb S(\mathcal S)}
 \bigl\{nf(v)+\sqrt{nw(v)}\,\Phi^{-1}(\varepsilon)\bigr\},
 \qquad L_n(\Psi)=-\sum_j c_j\ln\Psi_{X_j^n}.
\end{aligned}
\end{equation}
For $a\in\mathbb R$, the largest tail probability over symmetric vectors is
\begin{equation}\label{eq:12}
 A_n(a):=\sup_{\Psi\in\mathbb S(\operatorname{Sym}^n(\mathcal S))}
 \Pr_\Psi\{L_n(\Psi)\ge a\}.
\end{equation}

\begin{boxproposition}[Uniform quantile estimate]\label{res:3.1}
Put $L=\ln(en)$. There are $D,c>0$ such that for all sufficiently large $n$,
\begin{equation}\label{eq:13}
 A_n(\mathcal F_n+DL)\le 1-\varepsilon-c/\sqrt n,
 \qquad
 A_n(\mathcal F_n-DL)\ge 1-\varepsilon+c/\sqrt n.
\end{equation}
\end{boxproposition}

\paragraph{Application to coding.}
Let $U:A\to B\otimes E$ be a Stinespring isometry, so that
$\N(\rho)=\Tr_E U\rho U^\dagger$. Take $\mathcal S=\ran(I_R\otimes U)$,
$(X_1,X_2,X_3)=(R,B,E)$ and $(c_1,c_2,c_3)=(1,1,-1)$. Every
$v\in\mathbb S(\mathcal S)$ has the form
$\ket{v}=(I_R\otimes U)\ket{\phi^\rho}_{RA}$ for some input $\rho$ and
a purification $\ket{\phi^\rho}_{RA}$. For this purification,
$v_{RB}=\omega^\rho_{RB}$ as in~\eqref{eq:1}. By the Schmidt decomposition
across $RB:E$, $(I_{RB}\otimes\ln v_E)v=(\ln\omega^\rho_{RB}\otimes I_E)v$.
Thus
\begin{equation}\label{eq:14}
 h(v)v=\bigl[(\ln\omega^\rho_{RB}
             -\ln(\omega^\rho_R\otimes\omega^\rho_B))\otimes I_E\bigr]v.
\end{equation}
Taking the expectation and the squared norm after centering gives
$f(v)=I(\rho,\N)$ and $w(v)=V(\rho,\N)$, even when the two states in the
logarithms do not commute. Since every input occurs in this way, $\mathcal F_n$
is precisely the maximum in~\eqref{eq:3}.

For integer $M\ge 1$ and $s>0$, Appendix~\ref{sec:A} proves
\begin{equation}\label{eq:15}
\begin{aligned}
 A_n(\ln M+2s)-2e^{-s}
 &\le p_{\mathrm{ea}}(n,M)\le p_{\mathrm{ns}}(n,M)\\
 &\le p_{\mathrm{MW}}(n,M)\le A_n(\ln M-2s)+2e^{-s}.
\end{aligned}
\end{equation}
The last inequality also holds for real $M\ge 1$.

\begin{proof}[Proof of Theorem~\ref{res:1.1} assuming Proposition~\ref{res:3.1}]
Take $s=2L$ in~\eqref{eq:15}. Since $2e^{-2L}=o(n^{-1/2})$,
\eqref{eq:13} excludes every $\ln M\ge\mathcal F_n+(D+4)L$.
For $M=\lfloor\exp(\mathcal F_n-(D+4)L)\rfloor\ge 1$, the strict margin
in~\eqref{eq:13} gives $p_{\mathrm{ea}}(n,M)>1-\varepsilon$, so the
required code exists even if the supremum in~\eqref{eq:8} is not attained. If the floor is zero, one
message suffices. This proves~\eqref{eq:3}.

For the block restriction stated after Theorem~\ref{res:1.1}, choose bases
adapted to the decomposition and let $R_i$ be the copy of $A_i$. The Choi
matrix $J_{\N}$ is block-diagonal on $R$. Dephasing each reference
in~\eqref{eq:9} in these blocks preserves feasibility and the objective.
Averaging over simultaneous permutations preserves this property.
The purification $(\sqrt{\tau}\otimes U^{\otimes n})\ket{\Gamma}^{\otimes n}$
used in the converse then belongs to the symmetric power of
$\bigoplus_i R_i\otimes UA_i$. Thus the upper bound in~\eqref{eq:15} holds
on this smaller subspace. The lower bound holds by restriction. Its one-site
vectors purify exactly the block-diagonal inputs, so the same argument proves
the restricted formula.
\end{proof}

It remains to prove Proposition~\ref{res:3.1}. We first replace the
state-dependent logarithms by a common observable. Section~\ref{sec:4}
controls the evolution it generates on product vectors for short times.
Section~\ref{sec:5} uses this estimate to bound the largest eigenvalue
of a smoothed spectral projection on the entire symmetric power.

\subsection{Universal states and regularized logarithms}\label{sec:3.2}

Let $e_j=\prod_{k\ne j}|X_k|$ be the dimension of the complementary system.
Fix integers $b_j>\max\{|X_j|,e_j\}$ and set $\kappa_j=b_j-e_j$.
Let $\nu_{j,n}$ be the normalized projection onto
$\operatorname{Sym}^n(X_j\otimes\mathbb C^{b_j})$ traced over the ancillary
factors. With $D_n(d)=\binom{n+d-1}{d-1}$ it satisfies
\begin{equation}\label{eq:16}
 \nu_{j,n}=
 \frac{\sum_{\pi\in\mathfrak S_n}b_j^{\#\mathrm{cycles}(\pi)}P_\pi}
 {n!\,D_n(|X_j|b_j)},
 \qquad
 \theta\le D_n(|X_j|b_j)\nu_{j,n}
\end{equation}
for every permutation-invariant state $\theta$ on $X_j^n$. Indeed, the
permutation expansion follows by partial trace, and a canonical purification
of $\theta$ lies in the indicated symmetric subspace.
In particular $\nu_{j,n}$ is faithful and commutes with $\theta$. Define
\begin{equation}\label{eq:17}
\begin{aligned}
 &\overline L_n=-\sum_j c_j\ln\nu_{j,n},\qquad
 h_n(v)=-\sum_j c_j\ln\frac{nv_{X_j}+\kappa_j I}{n+|X_j|\kappa_j},\\
 &H_n(v)=\sum_{i=1}^n h_n(v)_i,\qquad R_n(v)=\overline L_n-H_n(v).
\end{aligned}
\end{equation}
The operators $\overline L_n$ and $H_n(v)$ commute, as each tensor power
of a regularized marginal commutes with $\nu_{j,n}$. Similarly $\overline L_n$
commutes with $L_n(\Psi)$ for symmetric $\Psi$.

For commuting states $\sigma,\omega$ and a state $\theta$ dominated by
both $a\sigma$ and $b\omega$, the probability under $\theta$ that
$|\ln\sigma-\ln\omega|>u$ is at most $(a+b)e^{-u}$. On the common support,
use $\theta\le b\omega$ on $\{\sigma>e^u\omega\}$ and reverse the roles
on the other event. Applying this bound to each marginal and using~\eqref{eq:16}
gives constants $K_0,c_0>0$ such that for $x\ge 0$,
\begin{equation}\label{eq:18}
 \Pr_\Psi\{|L_n(\Psi)-\overline L_n|>K_0 L+x\}
 +\Pr_{v^{\otimes n}}\{|R_n(v)|>K_0 L+x\}\le K_0 e^{-c_0x}.
\end{equation}
For the second comparison, $v_{X_j}^{\otimes n}$ is dominated by
$e^{|X_j|\kappa_j}$ times the corresponding regularized product.
In particular $|\bra{v^{\otimes n}}R_n(v)\ket{v^{\otimes n}}|=O(L)$
uniformly in $v$. The two comparisons in~\eqref{eq:18} are separate.

\subsection{A quantitative first variation}\label{sec:3.3}

Write $\mu_v=\bra{v}h_n(v)\ket{v}$ and $h_n^\circ(v)=h_n(v)-\mu_v I$.
Define
\begin{equation}\label{eq:19}
 s_v=\frac{\sqrt n}{L}\|h_n^\circ(v)v\|,\qquad
 a_v=\frac{\sqrt n}{L}\|P_{\mathcal S}h_n^\circ(v)v\|,\qquad
 d_v=\frac{\mathcal F_n-nf(v)-\sqrt{nw(v)}\,\Phi^{-1}(\varepsilon)}{L}.
\end{equation}
In particular $0\le a_v\le s_v$ and $d_v\ge 0$. Uniformly in $v$,
\begin{equation}\label{eq:20}
 \|h_n^\circ(v)\|_\infty=O(L),\qquad n|\mu_v-f(v)|=O(1),\qquad
 \sqrt n\,\bigl|\|h_n^\circ(v)v\|-\sqrt{w(v)}\bigr|=O(1).
\end{equation}
The mean estimate follows by bounding the relative entropy to each
regularized marginal by $\ln(1+|X_j|\kappa_j/n)$. The last estimate
follows by Schmidt decomposition and $\lambda\ln^2(1+t/\lambda)\le Kt$
for $\lambda,t>0$. In fact, $\|(h_n(v)-h(v))v\|=O(n^{-1/2})$ uniformly
in $v$, so $h(v)v$ is continuous.

\begin{boxlemma}\label{res:3.2}
There is a constant $K_1$ independent of $n,v$ such that
$a_v\le K_1(1+\sqrt{d_v})$.
\end{boxlemma}

\begin{proof}
Regard the unit sphere as a real manifold, and replace $f$ by
$\widetilde f(v)=\sum_j c_jS(v_{X_j}+\kappa_j I/n)$.
The uniform change is $O(L/n)$ by scalar integration.
Its spherical gradient within $\mathcal S$ is $2P_{\mathcal S}h_n^\circ(v)v$
by differentiation and removal of the radial component. This gradient and
$v\mapsto\|h_n^\circ(v)v\|$ are Lipschitz with constant $O(L)$.
Indeed, write $v$ as a rectangular matrix $T$ across a bipartition. The map
$T\mapsto\ln(TT^\dagger+tI)T$ is the upper off-diagonal block of
$x\mapsto x\ln(x^2+t)$ applied to the Hermitian dilation of $T$.
On $[-1,1]$ the derivative is $O(L)$ for $t=\kappa_j/n$. The same
Lipschitz bound holds in Hilbert--Schmidt norm by expanding in the two
eigenbases. The normalizing scalar and centering preserve this bound.

If $a_v>0$, move along a unit-speed great circle in the gradient direction
for distance $r=a_v/(K_*\sqrt n)$ with a sufficiently large fixed $K_*$.
The gain in $\widetilde f$ is at least $La_vr/\sqrt n$.
The change in $\|h_n^\circ(v)v\|\,\Phi^{-1}(\varepsilon)/\sqrt n$ is
$O(Lr/\sqrt n)$. Using~\eqref{eq:20} at both endpoints and dividing the
gain in the objective in~\eqref{eq:11} by $L$ gives
\begin{equation}\label{eq:21}
 d_v\ge a_v^2/K_*-O(a_v)-O(1).
\end{equation}
This proves the assertion, which is immediate for $a_v=0$.
\end{proof}

\Needspace{7\baselineskip}
\section{Propagation of the number of exceptional sites}\label{sec:4}

Fix a unit vector $v\in\mathcal H$ and put $P_i=(|v\rangle\langle v|)_i$,
$Q_i=I-P_i$ and $W_v=I+\sum_{i=1}^n Q_i$. Thus $W_v-I$ counts the sites
orthogonal to $v$. We work on the symmetric power of the entire ambient
space, since $R_n(v)$ need not preserve $\operatorname{Sym}^n(\mathcal S)$.

\begin{boxlemma}[Propagation of number moments]\label{res:4.1}
For every nonnegative integer $s$ there exists a constant $K_s$ such that,
uniformly in $v$ and $|t|\le 1/L$,
\begin{equation}
 \bigl\|W_v^s\bigl(e^{\mathrm{i}tR_n(v)}-I\bigr)v^{\otimes n}\bigr\|
 \le K_s|t|L.
 \label{eq:22}
\end{equation}
\end{boxlemma}

The main estimate concerns a single site. Up to a scalar term, the
difference between the logarithms of the universal states on $n$ and
$n-1$ sites is the logarithm of a shifted sum of swaps. We factor this sum
on the symmetric power of the remaining sites. The strict inequality
$b_j>e_j$ gives a positive lower bound in this factorization, even if
$v_{X_j}$ has a kernel.

\subsection{Removing one site}\label{sec:4.1}

Distinguish site $i$ and fix a marginal $j$. Let $F_{ik}^{(j)}$
interchange the factors $X_j$ at sites $i$ and $k$. Define
\begin{equation}
 X_{ij}=b_jI+\sum_{k\ne i}F_{ik}^{(j)},\qquad
 M_{ij}=nv_{X_j}+\kappa_j I,
 \label{eq:23}
\end{equation}
where $M_{ij}$ acts on $X_j$ at site $i$. By \eqref{eq:16},
\begin{equation}
 \nu_{j,n}=\frac{1}{|X_j|b_j+n-1}\,\nu_{j,n-1}^{(\widehat i)}X_{ij}.
 \label{eq:24}
\end{equation}
Here $\nu_{j,n-1}^{(\widehat i)}$ acts on all sites except $i$, with
$\nu_{j,0}=1$. Indeed, in the permutation sum for $\nu_{j,n}$, a
permutation fixing $i$ gives one extra cycle. Every other permutation
is obtained uniquely by multiplying a permutation fixing $i$ by a
transposition $(ik)$ on the right, joining two cycles. The ratio of
the normalizing constants gives the denominator in \eqref{eq:24}.
The two factors commute since permutations of the remaining sites leave
$X_{ij}$ invariant. In particular, $X_{ij}$ is positive definite by
faithfulness of the universal states.

On $\mathcal H\otimes\operatorname{Sym}^{n-1}(\mathcal H)$ let
$N=\sum_{k\ne i}Q_k$ and $Y=I+N$. We will prove, for every $u\in\mathbb R$,
\begin{equation}
 \bigl\|Y^u(\ln X_{ij}-\ln M_{ij})P_iY^{-u-1/2}\bigr\|_\infty
 \le K_u\frac{L}{\sqrt n}.
 \label{eq:25}
\end{equation}
The half power on the right accounts for adding or removing one factor
orthogonal to $v$.

\paragraph{Factorization.}
Write $\mathcal H\simeq X_j\otimes\mathbb C^{e_j}$ in product bases.
On the symmetric powers define the annihilation operator
$\mathfrak a_\xi:\operatorname{Sym}^m(\mathcal H)\to
\operatorname{Sym}^{m-1}(\mathcal H)$ by
$\mathfrak a_\xi\psi=\sqrt m(\langle\xi|\otimes I)\psi$ for $m\ge1$,
and let $\mathfrak a_\xi$ vanish on the vacuum. Its adjoint inserts
$\xi$, symmetrizes and multiplies by $\sqrt{m+1}$ on the $m$-particle
space. These formulas give
\begin{equation}
 \mathfrak a_\xi\mathfrak a_\eta^\dagger
 -\mathfrak a_\eta^\dagger\mathfrak a_\xi=\langle\xi|\eta\rangle I,
 \qquad
 \mathfrak a_\eta^\dagger\mathfrak a_\xi
 =\sum_{k=1}^m(|\eta\rangle\langle\xi|)_k
 \quad\text{on }\operatorname{Sym}^m(\mathcal H).
 \label{eq:26}
\end{equation}
In the product basis $(|\alpha\beta\rangle)_{\alpha,\beta}$, define
the operator matrices
\begin{equation}
 A=(\mathfrak a_{|\alpha\beta\rangle})_{\alpha,\beta},\qquad
 B=(\langle\alpha\beta|v\rangle\mathfrak a_v)_{\alpha,\beta},\qquad
 Z=A-B.
 \label{eq:27}
\end{equation}
They map $\mathbb C^{e_j}\otimes\operatorname{Sym}^n(\mathcal H)$ to
$X_j\otimes\operatorname{Sym}^{n-1}(\mathcal H)$. We suppress the identity
on the complementary factor at site $i$. Extend $N$ to either symmetric
power by counting the factors orthogonal to $v$ there. The
$(\alpha,\gamma)$ entry of $AA^\dagger$ is
$e_j\delta_{\alpha\gamma}I+\sum_\beta\mathfrak a_{|\gamma\beta\rangle}^\dagger
\mathfrak a_{|\alpha\beta\rangle}$. The sum is the corresponding entry of
$\sum_{k\ne i}F_{ik}^{(j)}$. Also
$\mathfrak a_v\mathfrak a_v^\dagger=nI-N$ on the $(n-1)$-particle space.
Hence
\begin{equation}
 X_{ij}=AA^\dagger+\kappa_j I,\qquad
 BB^\dagger=(nI-N)v_{X_j},\qquad
 X_{ij}-M_{ij}=AZ^\dagger+ZB^\dagger-Nv_{X_j}.
 \label{eq:28}
\end{equation}

\paragraph{Weighted resolvents.}
The entries of $B$ preserve the count $N$, while those of $Z$ annihilate
vectors in modes orthogonal to $v$ and lower the count by one. On the
sector $N=r$ the norms of $Z$ and $Z^\dagger$ are at most $K\sqrt r$
and $K\sqrt{r+1}$, respectively. This follows from the formulas for
$\mathfrak a_\eta^\dagger\mathfrak a_\xi$ and
$\mathfrak a_\xi\mathfrak a_\xi^\dagger$ and the fixed matrix dimensions.
In particular,
\begin{equation}
 \bigl\|Y^uZY^{-u-1/2}\bigr\|_\infty
 +\bigl\|Y^uZ^\dagger Y^{-u-1/2}\bigr\|_\infty\le K_u.
 \label{eq:29}
\end{equation}
For $G_\lambda=(X_{ij}+\lambda I)^{-1}$, $\lambda\ge0$, we claim that
\begin{equation}
 \|Y^uG_\lambda Y^{-u}\|_\infty\le\frac{K_u}{1+\lambda},\qquad
 \|Y^uG_\lambda AY^{-u}\|_\infty\le\frac{K_u}{\sqrt{1+\lambda}}.
 \label{eq:30}
\end{equation}

To prove this, first use $Y_c=N+cI$ with $c\ge2$. Put
$E=Y_c^uAY_c^{-u}-A$ and $F=Y_c^uA^\dagger Y_c^{-u}-A^\dagger$. Then
$\|E\|_\infty+\|F\|_\infty\le K_u/\sqrt c$. Indeed, on the sector $N=r$,
the change in the weight for $Z$ or $Z^\dagger$ is bounded by
$|(1\pm1/(r+c))^u-1|\le K_u/(r+c)$, and distinct sectors are mapped
to orthogonal sectors. Now
\begin{equation}
 Y_c^u(X_{ij}+\lambda I)Y_c^{-u}
 =X_{ij}+\lambda I+EA^\dagger+AF+EF.
 \label{eq:31}
\end{equation}
Since $\kappa_j\ge1$, \eqref{eq:28} gives
$\|G_\lambda^{1/2}\|_\infty\le(1+\lambda)^{-1/2}$ and
$\|G_\lambda^{1/2}A\|_\infty\le1$. Thus the last three terms together,
multiplied on both sides by $G_\lambda^{1/2}$, have norm at most $1/2$
for a fixed sufficiently large $c=c(u)$. Inverting gives
\begin{equation}
 Y_c^uG_\lambda Y_c^{-u}=G_\lambda^{1/2}JG_\lambda^{1/2},\qquad
 \|J\|_\infty\le2.
 \label{eq:32}
\end{equation}
This proves the first bound for $Y_c$. Multiplication on the right by
$A+E$ proves the second. Replacing $Y_c$ by $Y$ only changes the
constants, since $Y_c^uY^{-u}$ and its inverse are uniformly bounded.

\paragraph{Integration.}
Put $D_\lambda=(M_{ij}+\lambda I)^{-1}$. Since $v_{X_j}$ is the
marginal on the distinguished factor,
\begin{align}
 \|D_\lambda P_i\|_\infty^2
 &=\Tr v_{X_j}D_\lambda^2
 \le K\min\left\{\frac{1}{n(1+\lambda)},\frac{1}{(1+\lambda)^2}\right\},
 \label{eq:33}\\
 \|B^\dagger D_\lambda P_i\|_\infty^2
 &\le n\Tr v_{X_j}^2D_\lambda^2
 \le K\min\left\{\frac{1}{n},\frac{n}{(1+\lambda)^2}\right\}.
 \label{eq:34}
\end{align}
Both estimates follow by diagonalizing $v_{X_j}$, using \eqref{eq:28}
for the second. We also have
$\|v_{X_j}D_\lambda\|_\infty\le\min\{n^{-1},(1+\lambda)^{-1}\}$ and
$\|NY^{-1/2}\|_\infty\le\sqrt n$. The logarithmic difference is
\begin{equation}
 \ln X_{ij}-\ln M_{ij}
 =\int_0^\infty G_\lambda(X_{ij}-M_{ij})D_\lambda\,\mathrm d\lambda.
 \label{eq:35}
\end{equation}
Insert \eqref{eq:28} and apply \eqref{eq:29} and \eqref{eq:30}.
Since $B^\dagger$ preserves $N$ and $D_\lambda,P_i$ commute with $N$,
we get
\begin{equation}
 \begin{aligned}[b]
 &\bigl\|Y^uG_\lambda(X_{ij}-M_{ij})D_\lambda P_iY^{-u-1/2}\bigr\|_\infty\\
 &\quad\le K_u\left(
 \frac{\|D_\lambda P_i\|_\infty}{\sqrt{1+\lambda}}
 +\frac{\|B^\dagger D_\lambda P_i\|_\infty}{1+\lambda}
 +\frac{\sqrt n\,\|v_{X_j}D_\lambda\|_\infty}{1+\lambda}\right)\\
 &\quad\le K'_u
 \begin{cases}
 \dfrac{1}{(1+\lambda)\sqrt n}&1+\lambda\le n,\\[3pt]
 (1+\lambda)^{-3/2}&1+\lambda>n.
 \end{cases}
 \end{aligned}
 \label{eq:36}
\end{equation}
Integrating proves \eqref{eq:25}.

\subsection{From one site to the full symmetric power}\label{sec:4.2}

\begin{proof}[Proof of Lemma~\ref{res:4.1}]
For each site $i$, put $D_i=-\sum_j c_j(\ln X_{ij}-\ln M_{ij})$.
By \eqref{eq:24}, $R_n(v)-D_i$ acts trivially on site $i$ up to
scalar terms. Consequently
\begin{equation}
 [W_v,R_n(v)]=\sum_{i=1}^n[Q_i,D_i]
 =\sum_{i=1}^n(Q_iD_iP_i-P_iD_iQ_i).
 \label{eq:37}
\end{equation}
These identities hold before restriction to the symmetric subspace.
For each $i$ the vectors used in \eqref{eq:25} need only be symmetric
on the other $n-1$ sites.

For every positive integer $m$ we claim that
\begin{equation}
 \bigl\|W_v^{-m/2}[W_v^m,R_n(v)]W_v^{-m/2}\bigr\|_\infty\le K_m L
 \quad\text{on }\operatorname{Sym}^n(\mathcal H).
 \label{eq:38}
\end{equation}
Expand the commutator as
$\sum_{a+b=m-1} W_v^a[W_v,R_n(v)]W_v^b$. For a symmetric vector
$\phi$ put $u=m/2-a-1/2$. Using $W_v=Y+Q_i$ and symmetry,
\begin{equation}
 \|Y^uQ_iW_v^a\phi\|
 \le K_m\|Q_i W_v^{(m-1)/2}\phi\|
 \le \frac{K_m}{\sqrt n}\|W_v^{m/2}\phi\|.
 \label{eq:39}
\end{equation}
Indeed, summing the middle squared norm over $i$ inserts $W_v-I$.
On the other hand, \eqref{eq:25} with exponent $-u$ gives
\begin{equation}
 \|Y^{-u}D_iP_iW_v^b\phi\|
 \le K_m\frac{L}{\sqrt n}\|Y^{1/2-u}P_iW_v^b\phi\|
 \le K_m\frac{L}{\sqrt n}\|W_v^{m/2}\phi\|,
 \label{eq:40}
\end{equation}
since $b+1/2-u=m/2$ and $Y=W_v$ on the range of $P_i$.
Cauchy--Schwarz bounds the contribution of $W_v^aQ_iD_iP_iW_v^b$
to the quadratic form by $K_mL\|W_v^{m/2}\phi\|^2/n$. Taking adjoints
and exchanging $a,b$ gives the same estimate for the other term.
Sum over $i,a,b$ and use that $\mathrm{i}[W_v^m,R_n(v)]$ is
self-adjoint to obtain \eqref{eq:38}.

For $s\ge1$, apply \eqref{eq:38} with $m=2s$ to the derivative of
$\|W_v^s e^{\mathrm{i}tR_n(v)}\phi\|^2$. Its absolute value is at most
$K_{2s}L\|W_v^s e^{\mathrm{i}tR_n(v)}\phi\|^2$. Gr\"onwall's
inequality therefore gives
\begin{equation}
 \|W_v^s e^{\mathrm{i}tR_n(v)}W_v^{-s}\|_\infty\le K_s
 \qquad (|t|\le1/L)
 \label{eq:41}
\end{equation}
on the symmetric power. Applying \eqref{eq:38} to $v^{\otimes n}$ gives
$\|(W_v^s-W_v^{-s})R_n(v)v^{\otimes n}\|\le K_{2s}L$.
The eigenspace of $W_v$ at eigenvalue one is spanned by $v^{\otimes n}$,
and $x^s-x^{-s}\ge(1-2^{-2s})x^s$ for $x\ge2$. Together with
$|\langle v^{\otimes n}|R_n(v)|v^{\otimes n}\rangle|\le KL$ this
implies $\|W_v^s R_n(v)v^{\otimes n}\|\le K_sL$. Finally,
\begin{equation}
 W_v^s(e^{\mathrm{i}tR_n(v)}-I)v^{\otimes n}
 =\mathrm{i}\int_0^t\bigl(W_v^s e^{\mathrm{i}rR_n(v)}W_v^{-s}\bigr)
 W_v^s R_n(v)v^{\otimes n}\,\mathrm dr.
 \label{eq:42}
\end{equation}
Taking norms proves \eqref{eq:22} for $s\ge1$. The case $s=0$ follows
from $s=1$ since $W_v\ge I$.
\end{proof}

\Needspace{7\baselineskip}
\section{A product vector for the largest eigenvalue}\label{sec:5}

We prove Proposition~\ref{res:3.1} by controlling a spectral tail on the
entire symmetric power through its value at one product vector. To choose
this vector, we compress a smooth majorant of the spectral projection
to the symmetric subspace and use an eigenvector corresponding to the
largest eigenvalue. No decomposition of its reduced states is needed.

\subsection{Smoothing and coherent vectors}\label{sec:5.1}

For unit vectors $v,z$ in $\mathcal H$, write
$\delta(v,z)=\sqrt{1-|\langle v|z\rangle|^2}$ for the trace distance
between the corresponding pure states. For the invariant probability
measure on $\mathbb S(\mathcal S)$,
\begin{equation}\label{eq:43}
 D_n(|\mathcal S|)\int |z^{\otimes n}\rangle\langle z^{\otimes n}|\,
 \mathrm{d}z=I_{\operatorname{Sym}^n(\mathcal S)}.
\end{equation}
This follows by unitary invariance and the trace. For any
$v\in\mathbb S(\mathcal S)$ and $p>2|\mathcal S|$,
\begin{equation}\label{eq:44}
 D_n(|\mathcal S|)\int (1+\sqrt n\,\delta(v,z))^{-p}\,\mathrm{d}z
 \le K_p.
\end{equation}
Indeed, $\Pr\{\delta(v,z)\le x\}=x^{2(|\mathcal S|-1)}$ for $0<x\le1$,
as seen by normalizing a complex Gaussian vector. For $|\mathcal S|=1$
the distance vanishes identically.

Fix a nonnegative smooth majorant $m$ of $\mathbf 1_{[0,\infty)}$
such that $|m(x)-\mathbf 1_{[0,\infty)}(x)|\le K_P(1+|x|)^{-P}$ for
an arbitrarily large fixed $P$, and such that the Fourier transform of
$m'$ is bounded and supported in $[-\xi,\xi]$. Here $\xi\in(0,1)$
will be chosen sufficiently small, independently of $n$. To construct
$m$, convolve the step function with a normalized even kernel proportional
to $\operatorname{sinc}^{2l+2}(ax)$, where
$\operatorname{sinc}(u)=\sin(u)/u$. The error is bounded by
$K(1+|x|)^{-2l-1}$. Add a sufficiently large multiple of
\begin{equation}\label{eq:45}
 \operatorname{sinc}^{2l}(ax)+\operatorname{sinc}^{2l}(ax-\pi/2).
\end{equation}
This is bounded above and below by positive multiples of
$(1+|x|)^{-2l}$. Take $2l\ge P$ and $(2l+2)a\le\xi$. The Fourier
support follows from the integral representation of $\operatorname{sinc}$
as the average of complex exponentials on $[-1,1]$. In particular,
integrating Fourier inversion for $m'$ from zero to $x$ gives a
representation of $m(x)-m(0)$ with kernel
$(e^{\mathrm{i}ux}-1)/(\mathrm{i}u)$.

For a threshold $T$ set $B=m((\overline L_n-TI)/L)$ and
$b(v)=\langle v^{\otimes n}|B|v^{\otimes n}\rangle$.
Let $\psi$ be a unit eigenvector for the largest eigenvalue $\lambda$
of the compression of $B$ to $\operatorname{Sym}^n(\mathcal S)$.
Choose $v\in\mathbb S(\mathcal S)$ maximizing
$|\langle v^{\otimes n}|\psi\rangle|$. By~\eqref{eq:43} this maximum
is positive. Inserting~\eqref{eq:43} into
$(\lambda-b(v))\langle\psi|v^{\otimes n}\rangle
=\langle\psi|(B-b(v)I)|v^{\otimes n}\rangle$
and dividing by the maximum gives
\begin{equation}\label{eq:46}
 |\lambda-b(v)|\le D_n(|\mathcal S|)\int
 \bigl|\langle z^{\otimes n}|(B-b(v)I)|v^{\otimes n}\rangle\bigr|\,
 \mathrm{d}z.
\end{equation}
This choice eliminates the need for a uniform lower bound on the overlap
of an arbitrary symmetric vector with a prescribed product.

\subsection{The kernel estimates}\label{sec:5.2}

Recall $s_v$ and $a_v$ from~\eqref{eq:19}. For each fixed integer
$p>2|\mathcal S|$ and all $v,z\in\mathbb S(\mathcal S)$, we claim
\begin{align}
 \bigl|\langle z^{\otimes n}|(B-b(v)I)|v^{\otimes n}\rangle\bigr|
 &\le K_p(1+s_v)^{p+2}(1+\sqrt n\,\delta(v,z))^{-p},
 \label{eq:47}\\
 \bigl|\langle z^{\otimes n}|(B-b(v)I)|v^{\otimes n}\rangle\bigr|
 &\le K_p\frac{1+a_v}{1+s_v}(1+\sqrt n\,\delta(v,z))^{-p}
 \quad\text{if }a_v\le s_v/2.
 \label{eq:48}
\end{align}
All constants here are independent of $T$. We will also use~\eqref{eq:47}
with $2p$ in place of $p$.

To prove the claims, fix $|u|\le\xi$ and set
$U=e^{\mathrm{i}u h_n^\circ(v)/L}$ and $y=Uv$. Since $\overline L_n$
and $H_n(v)$ commute, Lemma~\ref{res:4.1} at time $u/L$ gives
\begin{equation}\label{eq:49}
 e^{\mathrm{i}u\overline L_n/L}v^{\otimes n}
 =e^{\mathrm{i}un\mu_v/L}\bigl(y^{\otimes n}+\chi\bigr),
 \qquad \|W_y^k\chi\|\le K_k|u|
\end{equation}
for each fixed integer $k\ge0$. Indeed,
$\chi=U^{\otimes n}(e^{\mathrm{i}uR_n(v)/L}-I)v^{\otimes n}$
and $W_y=U^{\otimes n}W_v(U^\dagger)^{\otimes n}$.
On $z^{\otimes n}$, the observable $W_y-I$ has a binomial distribution
with mean $n\delta(z,y)^2$. Thus for every $z\in\mathbb S(\mathcal S)$,
\begin{equation}\label{eq:50}
 |\langle z^{\otimes n}|\chi\rangle|
 \le K_k |u|(1+\sqrt n\,\delta(z,y))^{-2k}.
\end{equation}
Indeed, apply Cauchy--Schwarz with $W_y^{-k}$ and split the binomial
law at half its mean, using the exponential lower-tail bound there.

After subtracting the diagonal matrix element times $\langle z|v\rangle^n$,
the product part is
$\langle z|y\rangle^n-(\langle z|v\rangle\langle v|y\rangle)^n$
up to a phase. We have
\begin{equation}\label{eq:51}
 n\bigl|\langle z|y\rangle-\langle z|v\rangle\langle v|y\rangle\bigr|
 \le \sqrt n\,\delta(v,z)\,|u|\min\{s_v,a_v+K|u|s_v\}.
\end{equation}
The bound with $s_v$ follows from $\|y-v\|\le |u|\|h_n^\circ(v)v\|/L$.
For the other bound, recall that $z-\langle v|z\rangle v$ lies in
$\mathcal S$ and is orthogonal to $v$, and that
$\|y-v-\mathrm{i}u h_n^\circ(v)v/L\|
\le u^2\|h_n^\circ(v)\|_\infty\|h_n^\circ(v)v\|/(2L^2)$.
We bound the difference of powers using
$|x^n-(x')^n|\le n|x-x'|\max\{|x|,|x'|\}^{n-1}$ for complex scalars $x,x'$.

For the crude bound, $\sqrt n\,\delta(v,y)\le |u|s_v$ implies
$1+\sqrt n\,\delta(v,z)\le(1+s_v)(1+\sqrt n\,\delta(z,y))$
by the triangle inequality. Both the product term and the error terms,
including the subtracted diagonal, are consequently bounded by
$K_p|u|(1+s_v)^{p+2}(1+\sqrt n\,\delta(v,z))^{-p}$, using
$|\langle z|y\rangle|^{n-1}\le\exp[-(n-1)\delta(z,y)^2/2]$
and $2k\ge p+1$ for the error. Integrating against the Fourier kernel
of $m$, whose absolute value away from zero is bounded by $K/|u|$
after the constant cancels, proves~\eqref{eq:47}.

If $a_v\le s_v/2$, the component of $h_n^\circ(v)v$ orthogonal to
$\mathcal S$ has norm at least $\sqrt{3}\,\|h_n^\circ(v)v\|/2$.
For sufficiently small fixed $\xi$, the same Taylor estimate gives
\begin{equation}\label{eq:52}
 \sqrt n\,\delta(z,y)\ge\sqrt n\,\|(I-P_{\mathcal S})y\|\ge c|u|s_v,
 \qquad
 \sqrt n\,\delta(z,y)\ge c'\bigl(\sqrt n\,\delta(v,z)+|u|s_v\bigr).
\end{equation}
The second inequality uses the triangle inequality again. These bounds
also apply when $z=v$, in which case $\delta(v,z)=0$. Thus the two error
terms are at most $K_k|u|(1+\sqrt n\,\delta(v,z)+|u|s_v)^{-2k}$ in total.
The product term is at most
\begin{equation}\label{eq:53}
 K\sqrt n\,\delta(v,z)(|u|a_v+u^2s_v)
 \exp[-c(n\delta(v,z)^2+u^2s_v^2)]\qquad(n\ge2).
\end{equation}
We integrate both bounds against $K\,\mathrm{d}u/|u|$ on $[-\xi,\xi]$.
For the error terms, writing $r=\sqrt n\,\delta(v,z)$, we have
$\int_{-\xi}^{\xi}(1+r+|u|s_v)^{-2k}\,\mathrm{d}u
\le K_p(1+r)^{-p}/(1+s_v)$ for $2k\ge p+1$.
This follows by bounding the integrand by $(1+r)^{-2k}$ for $s_v\le1$
and extending the integral to the real line for $s_v>1$.
For~\eqref{eq:53}, the integrals of $1$ and $|u|s_v$ against
$e^{-cu^2s_v^2}\,\mathrm{d}u$ on this interval are both
$O((1+s_v)^{-1})$. This proves~\eqref{eq:48}.

\subsection{Comparison at the optimizing threshold}\label{sec:5.3}

Take $T=\mathcal F_n+DL$ for a sufficiently large fixed $D$. Then
\begin{equation}\label{eq:54}
 \frac{T-n\mu_v}{L}=s_v\Phi^{-1}(\varepsilon)+d_v+D+O(1/L).
\end{equation}
We first record two scalar estimates. For $s_v\ge1$,
\begin{equation}\label{eq:55}
 b(v)\le1-\Phi\left(\frac{T-n\mu_v}{Ls_v}\right)+\frac{K}{s_v}.
\end{equation}
Indeed, $H_n(v)$ on $v^{\otimes n}$ is the sum of independent observables
with total standard deviation $Ls_v$ and centered summands bounded by
$KL$. Berry--Esseen gives a distribution function error at most $K/s_v$
and a probability at most $K/s_v$ in every interval of length $L$.
In the joint measurement of $H_n(v)$ and $\overline L_n$ the probability
of $|R_n(v)|>K'L$ is $O(n^{-3})$ for sufficiently large $K'$
by~\eqref{eq:18}. On the complementary event we compare with the step
at $T$ for $H_n(v)$ by summing the smoothing error over intervals of
length $L$ on either side of $T$. The resulting bound is $O(1/s_v)$
for $P>1$. This proves~\eqref{eq:55}.

For a fixed constant $A_0$, suppose instead that
$s_v\le A_0(1+\sqrt{d_v})$. For any prescribed positive integer $J$,
taking $P$ sufficiently large gives
\begin{equation}\label{eq:56}
 \|Bv^{\otimes n}\|\le K_{J,A_0}(1+d_v+D)^{-J}
\end{equation}
for $D$ sufficiently large depending on $A_0$ and $\varepsilon$.
In fact $T-n\mu_v\ge(d_v+D)L/2$ by~\eqref{eq:54}. Bernstein's inequality
bounds the probability that $H_n(v)-n\mu_v$ exceeds $(d_v+D)L/8$ by
$2\exp[-c(d_v+D)^2/(s_v^2+d_v+D)]$.
The analogous probability for $R_n(v)$ is exponentially small in
$d_v+D$ by~\eqref{eq:18}. Outside these two events the argument of
$m$ is at most $-(d_v+D)/4$. Squaring and integrating gives~\eqref{eq:56}.

\begin{proof}[Proof of Proposition~\ref{res:3.1}]
Fix an integer $p>2|\mathcal S|$ and choose the majorant with $P\ge4p+12$.
Let $v$ be as in~\eqref{eq:46}. When $s_v\ge1$ and $a_v\le s_v/2$,
equations~\eqref{eq:44}, \eqref{eq:48} and~\eqref{eq:55} imply
\begin{equation}\label{eq:57}
 \lambda\le1-\Phi\left(\Phi^{-1}(\varepsilon)+\frac{d_v+D-1}{s_v}\right)
 +\frac{K_2(1+a_v)}{s_v}
\end{equation}
for all large $n$. Choose a small constant $\eta>0$ so that $\eta<1/2$
and $2K_2\eta<\Phi(\Phi^{-1}(\varepsilon)+1)-\varepsilon$.
If $(1+a_v)/s_v\le\eta$, with the ratio taken as infinite for $s_v=0$,
the hypotheses of~\eqref{eq:57} hold. For $(d_v+D-1)/s_v\ge1$
this gives a fixed strict gap below $1-\varepsilon$.
Otherwise, the normal density on
$[\Phi^{-1}(\varepsilon),\Phi^{-1}(\varepsilon)+1]$ has a positive
minimum $c_\varepsilon$. Choose $D$ large enough that
\begin{equation}\label{eq:58}
 c_\varepsilon(d_v+D-1)\ge K_2\bigl(1+K_1(1+\sqrt{d_v})\bigr)+1
 \quad\text{for all }d_v\ge0.
\end{equation}
Lemma~\ref{res:3.2} then yields $\lambda\le1-\varepsilon-1/s_v$.

In the remaining case, including $s_v=0$, we have
$s_v\le A_0(1+\sqrt{d_v})$ by Lemma~\ref{res:3.2}, for a fixed $A_0$
depending on $\eta$. The kernel on the left of~\eqref{eq:47} is at most
$2\|Bv^{\otimes n}\|$. Taking the geometric mean of this bound
and~\eqref{eq:47} with exponent $2p$ yields
\begin{equation}\label{eq:59}
 |\lambda-b(v)|\le K_p(1+s_v)^{p+1}\|Bv^{\otimes n}\|^{1/2}
\end{equation}
by~\eqref{eq:46} and~\eqref{eq:44}. Use~\eqref{eq:56} with $J=2p+4$
and increase $D$ so that the right-hand side of~\eqref{eq:59} and $b(v)$
sum to at most $(1-\varepsilon)/2$. The constants in~\eqref{eq:57}
do not change when $D$ is increased.

The spectral projection of $\overline L_n$ onto $[T,\infty)$ is bounded
above by $B$. Since $s_v=O(\sqrt n)$, the upper bound for the spectral tail of
$\overline L_n$ follows in all cases with a margin $c/\sqrt n$.
Passing back to $L_n(\Psi)$ costs a further constant times $L$ in
threshold and $O(n^{-3})$ in probability by~\eqref{eq:18}.

For the lower bound take a maximizing $v$ in~\eqref{eq:11}.
Then $d_v=0$. At threshold $\mathcal F_n-DL$, Berry--Esseen applied
to $H_n(v)$ gives a tail at least $1-\varepsilon+c/(1+s_v)$ for
sufficiently large $s_v$ and $D$. Indeed, the gain in the normal tail
is at least $c'_\varepsilon\min\{(D-1)/s_v,1\}$ and the approximation
error is $O(1/s_v)$. For bounded $s_v$ the same strict bound follows
by Chebyshev's inequality after increasing $D$. Applying the two
comparisons in~\eqref{eq:18} successively and increasing the threshold
allowance by $O(L)$ proves~\eqref{eq:13}.
\end{proof}

\paragraph{A fixed observable on one factor.}
We record a variant of Proposition~\ref{res:3.1} for use in
Section~\ref{sec:8}. If $c_j=0$, we may include a fixed Hermitian
operator $H$ on $X_j$ in $h(v)$ and add $\sum_{i=1}^n H_i$ to
$L_n(\Psi)$, where $H_i$ denotes $H$ at site $i$.
In~\eqref{eq:11} we then use the mean and variance of the modified $h(v)$.
Indeed, add $H$ to $h_n(v)$ and the same sum to $\overline L_n$ and
$H_n(v)$ in~\eqref{eq:17}. These terms commute with all the marginal
logarithms that occur, since the coefficient of $X_j$ is zero.
Both differences in~\eqref{eq:18} and the operator $R_n(v)$ are unchanged.
The mean $f$ and its regularization both acquire the quadratic form
$\langle v|H|v\rangle$. Its spherical gradient is
$2P_{\mathcal S}(H-\langle v|H|v\rangle I)v$, which is Lipschitz.
Thus~\eqref{eq:20} and Lemma~\ref{res:3.2} still hold.
Lemma~\ref{res:4.1} concerns only $R_n(v)$, and the estimates of
Section~\ref{sec:5} use the modified single-site operator through
these same bounds and its product evolution. This proves~\eqref{eq:13}
also in this setting.

\Needspace{7\baselineskip}
\section{Geometry of the optimizing inputs}\label{sec:6}

Restrict $B$ to the support of $\N(I_A)$. Let $\N^c$ denote the
complementary channel associated with a Stinespring isometry
$U:A\to B\otimes E$ of $\N$, so $\N^c(\rho)=\Tr_B U\rho U^\dagger$.
For a faithful state $\sigma$ on $B$, define
\begin{equation}\label{eq:60}
 g_\sigma(\rho):=I(\rho,\N)+D(\N(\rho)\Vert\sigma)
 = S(\rho)-S(\N^c(\rho))-\Tr\N(\rho)\ln\sigma .
\end{equation}
The difference of the two entropies on the right is the conditional
entropy of $B$ given the environment in the state $U\rho U^\dagger$.
Hence $g_\sigma$ is concave. Adding $S(\N(\rho))$ to this conditional
entropy also proves concavity of $I(\rho,\N)$ in $\rho$.

\subsection{The output of an optimal input}\label{sec:6.1}

We first record a boundary expansion that we will use twice.
If $\rho,\tau$ are states and $P$ projects onto $\supp\rho$, then,
as $t\to0^+$,
\begin{equation}\label{eq:61}
 S((1-t)\rho+t\tau)
 = S(\rho)+t\ln(1/t)\Tr[(I-P)\tau]+O(t).
\end{equation}
Indeed, the positive eigenvalues of $\rho$ change by $O(t)$. The
remaining eigenvalues are $O(t)$ and sum to
$t\Tr[(I-P)\tau]+O(t^2)$. To see the latter claim, the spectral
projection onto this cluster is analytic at zero by the contour
integral for the resolvent. Its derivative has zero diagonal blocks
relative to $P$ and $I-P$ by differentiation of the projection
identity. Thus the derivative of the cluster sum is $\Tr[(I-P)\tau]$.
Each eigenvalue $x=O(t)$ contributes $-x\ln x=x\ln(1/t)+O(t)$.

Let $\rho_*\in\mathcal A$ and $\sigma=\N(\rho_*)$. Write $P,Q$ for
the support projections of $\rho_*,\N^c(\rho_*)$, respectively. We have
$(I_B\otimes Q)UP=UP$ and hence $(\N^c)^\dagger(Q)\ge P$. For
$\rho\in\cD(A)$, set $\rho_t=(1-t)\rho_*+t\rho$. In the expansion of
$I(\rho_t,\N)$ the coefficient of $t\ln(1/t)$ is
\begin{equation}\label{eq:62}
 \Tr\rho\bigl((\N^c)^\dagger(Q)-P\bigr)
 +\Tr[(I_B-P_\sigma)\N(\rho)],
\end{equation}
where $P_\sigma$ projects onto $\supp\sigma$. Both terms are
nonnegative. Taking $\rho=I_A/|A|$ shows that $\sigma$ must be
faithful since otherwise the mutual information would increase.

For arbitrary $\rho$, concavity of $g_\sigma$ and faithfulness of
$\sigma$ give
\begin{equation}\label{eq:63}
 \Cea(\N)+t\bigl(g_\sigma(\rho)-\Cea(\N)\bigr)
 \le g_\sigma(\rho_t)
 \le \Cea(\N)+D(\N(\rho_t)\Vert\sigma)
 =\Cea(\N)+O(t^2).
\end{equation}
The last equality follows from smoothness of the relative entropy at
$\sigma$ and the vanishing of its first variation in traceless
directions. It follows that $g_\sigma(\rho)\le\Cea(\N)$, and
\begin{equation}\label{eq:64}
 \Cea(\N)-I(\rho,\N)
 =\Cea(\N)-g_\sigma(\rho)+D(\N(\rho)\Vert\sigma).
\end{equation}
In particular, all inputs in $\mathcal A$ have the same output $\sigma$.

\subsection{Reduction to irreducible input spaces}\label{sec:6.2}

Whenever a nontrivial projection commutes with all $\N^\dagger(Z)$,
$Z\in\mathcal B(B)$, we split the input space into its range and
kernel. By trace duality this condition is equivalent to $\N$
annihilating the two off-diagonal blocks. Repeating the procedure on
the restricted channels gives $A=\bigoplus_i A_i$ with projections
$P_i$ and channels $\N_i$ on $A_i$ such that
$\N(\rho)=\sum_i\N_i(P_i\rho P_i)$. Each $\N_i$ is irreducible in
the sense that the only projections commuting with every
$\N_i^\dagger(Z)$ are $0$ and $I_{A_i}$. We identify a state on $A_i$
with its extension by zero to $A$. In particular, for
$\rho\in\cD(A_i)$, $g_\sigma(\rho)=I(\rho,\N_i)+D(\N_i(\rho)\Vert\sigma)$.

Conjugating the input by $\sum_i e^{\mathrm i\theta_i}P_i$ leaves
the channel output unchanged, even in the presence of a reference.
It therefore preserves $I(\rho,\N)$. By concavity, averaging over
the phases gives a block-diagonal optimizer from any optimizer.
Choose isometries $U_i:A_i\to B\otimes E_i$ for the restricted
channels and take $U=\bigoplus_i U_i$ with environment
$\bigoplus_i E_i$. For a block-diagonal input the environment state
is also block-diagonal with the same weights. Thus \eqref{eq:60} gives
\begin{equation}\label{eq:65}
 g_\sigma\Bigl(\bigoplus_i p_i\rho_i\Bigr)
 =\sum_i p_i g_\sigma(\rho_i),\qquad
 \max_{\rho\in\cD(A_i)}g_\sigma(\rho)\le\Cea(\N).
\end{equation}
The upper bound follows from \eqref{eq:64} for the capacity-achieving output $\sigma$.

\begin{boxlemma}[Strict curvature on each irreducible input space]\label{res:6.1}
For every faithful reference state $\sigma$, the restriction of
$g_\sigma$ to $\cD(A_i)$ has a unique maximizer $\rho_i^*$, which is
faithful on $A_i$. Its Hessian at $\rho_i^*$ is strictly negative on
the space of traceless Hermitian perturbations on $A_i$. In particular,
there is $c_i>0$ such that
\begin{equation}\label{eq:66}
 g_\sigma(\rho_i^*)-g_\sigma(\rho)
 \ge c_i\|\rho-\rho_i^*\|_2^2\qquad(\rho\in\cD(A_i)).
\end{equation}
\end{boxlemma}

\begin{proof}
Fix $i$ and restrict $E_i$ to $\supp\N_i^c(I_{A_i})$. Let $\rho$ be
a maximizer on $\cD(A_i)$, which exists by compactness. If $P,Q$
project onto the supports of $\rho,\N_i^c(\rho)$, then
$(\N_i^c)^\dagger(Q)\ge P$ as above. Applying \eqref{eq:61} to
$g_\sigma$ in the direction of $I_{A_i}/|A_i|$ shows that
$(\N_i^c)^\dagger(Q)=P$. Hence $(I_B\otimes Q)U_i=U_iP$, since the
squared norm of the difference on every vector vanishes. This implies
that $P$ commutes with $U_i^\dagger(Z\otimes I)U_i=\N_i^\dagger(Z)$
for every $Z$. Thus $P=I_{A_i}$.

We show that the Hessian is strictly negative at every faithful
$\rho\in\cD(A_i)$. For a faithful state $\rho$ on any system, let
$L_\rho$ and $R_\rho$ denote left and right multiplication by $\rho$
on Hilbert--Schmidt space. For every Hermitian $h$,
\begin{equation}\label{eq:67}
 \Tr h\,\mathrm D\ln(\rho)[h]
 =\int_0^\infty
 \langle h,(L_\rho+sR_\rho)^{-1}h\rangle_{\mathrm{HS}}
 \,\frac{ds}{1+s}.
\end{equation}
This follows by diagonalizing $\rho$ and integrating the divided
differences of $\ln$. For faithful $\rho\in\cD(A_i)$ and traceless
$h$, the negative of the second derivative of $g_\sigma(\rho+th)$ at
$t=0$ is the difference between this integral and the one obtained
by replacing $(\rho,h)$ with $(\N_i^c(\rho),\N_i^c(h))$.

For each $s>0$, the first integrand dominates the second. Indeed,
the variational formula
\begin{equation}\label{eq:68}
 \langle h,(L_\rho+sR_\rho)^{-1}h\rangle_{\mathrm{HS}}
 =\max_X\left\{2\operatorname{Re}\Tr h^\dagger X
              -\Tr\rho(XX^\dagger+sX^\dagger X)\right\}
\end{equation}
has the unique maximizer $X_s=(L_\rho+sR_\rho)^{-1}h$. Insert
$X=(\N_i^c)^\dagger(Y_s)$, where
$Y_s=(L_{\N_i^c(\rho)}+sR_{\N_i^c(\rho)})^{-1}\N_i^c(h)$ is the
corresponding maximizer on $E_i$. The Schwarz inequality for the
unital completely positive map $(\N_i^c)^\dagger$ bounds the
quadratic penalty from above by
$\Tr\N_i^c(\rho)(Y_sY_s^\dagger+sY_s^\dagger Y_s)$, proving the
comparison.

If the second derivative vanishes, continuity implies equality for
every $s>0$. At $s=1$ the optimizers $X_1$ and $Y_1$ are Hermitian.
Equality in the variational formula implies
$X_1=(\N_i^c)^\dagger(Y_1)$. Equality in the Schwarz bound, together
with faithfulness of $\rho$, yields $(\N_i^c)^\dagger(Y_1^2)=X_1^2$.
Expanding the squared norm of $(I_B\otimes Y_1)U_i-U_iX_1$ on each
vector gives zero. Thus $X_1$ commutes with every $\N_i^\dagger(Z)$.
Irreducibility forces $X_1$ to be scalar. Since $h=\rho X_1+X_1\rho$,
the condition $\Tr h=0$ implies $h=0$.

Strict curvature at a maximizer excludes any other maximizer by
concavity. Taylor expansion gives \eqref{eq:66} locally, and
compactness gives it on the remainder of the state space.
\end{proof}

\Needspace{7\baselineskip}
\section{Evaluation of the first correction beyond dispersion}\label{sec:7}

We use the decomposition of Section~\ref{sec:6} and the
capacity-achieving output $\sigma$. For $\rho\in\cD(A_i)$, we apply
\eqref{eq:7} to $\N_i$ with $R_i\simeq A_i$ and write
$\omega^\rho_{R_iB}$ for the resulting joint state. Define
\begin{equation}\label{eq:69}
 \begin{aligned}
 J&:=\{i:g_\sigma(\rho_i^*)=\Cea(\N)\},\qquad
 v_i:=V\bigl(\omega^{\rho_i^*}_{R_iB}\Vert(\rho_i^*)^{\mathrm T}\otimes\sigma\bigr),\\
 \mathcal P&:=\Bigl\{p:\ p\text{ is a probability vector supported on }J,\ 
             \sum_i p_i\N_i(\rho_i^*)=\sigma\Bigr\}.
 \end{aligned}
\end{equation}
We call the blocks in $J$ active. For $\rho\in\cD(A_i)$, the relative
entropy in \eqref{eq:5} equals $g_\sigma(\rho)$. By \eqref{eq:65}
and Lemma~\ref{res:6.1}, it equals $\Cea(\N)$ exactly when $i\in J$
and $\rho=\rho_i^*$. The variance in \eqref{eq:5} is then $v_i$.

Equations \eqref{eq:64} and \eqref{eq:65} imply that the
block-diagonal optimizers are precisely $\bigoplus_i p_i\rho_i^*$
with $p\in\mathcal P$. For a block-diagonal input the reference-output
state and the product of its marginals are both direct sums with the
same weights $p_i$. Thus at such an optimizer the variance is
$\sum_i p_i v_i$.

The minimum and maximum of this linear function on $\mathcal P$ equal
$V_-$ and $V_+$. To see this without assuming uniqueness of the
maximizing input, compare the unrestricted and block-diagonal maxima
in \eqref{eq:3}. For continuous functions $f,u$ on a compact domain,
\begin{equation}\label{eq:70}
 \lim_{\lambda\to0^+}\frac{\max(f+\lambda u)-\max f}{\lambda}
 =\max_{\operatorname{arg\,max} f}u .
\end{equation}
This follows by taking limit points of maximizers on the left and
testing a maximizer on the right. The continuity of $V(\rho,\N)$,
including at inputs of deficient rank, follows from \eqref{eq:20}
and the continuity of the canonical purification used in \eqref{eq:7}.
Apply \eqref{eq:70} with $f=I(\cdot,\N)$ and $u=\sqrt V$ for
$\varepsilon>1/2$ or $u=-\sqrt V$ for $\varepsilon<1/2$, taking
$\lambda=|\Phi^{-1}(\varepsilon)|/\sqrt n$. The unrestricted and
block-diagonal maxima in \eqref{eq:3} differ by $O(\ln n)$.
Dividing their difference by $\sqrt n$ gives the assertion.

\subsection{A quadratic expansion in the block probabilities}\label{sec:7.1}

Work in the real vector space $\mathcal Y=\{Y=Y^\dagger:\Tr\sigma Y=0\}$.
We identify its dual with the traceless Hermitian matrices via the
trace pairing $\langle D,Y\rangle=\Tr DY$. For $Y$ near zero let
\begin{equation}\label{eq:71}
 \begin{aligned}
 \Lambda(Y)&=\ln\Tr\exp(\ln\sigma+Y),\qquad
 \sigma_Y=\exp(\ln\sigma+Y-\Lambda(Y)I),\\
 G_i(Y)&:=\max_{\rho\in\cD(A_i)}g_{\sigma_Y}(\rho)
 =\Lambda(Y)+\max_{\rho\in\cD(A_i)}
 \{g_\sigma(\rho)-\Tr\N_i(\rho)Y\}.
 \end{aligned}
\end{equation}
By Lemma~\ref{res:6.1} and the implicit function theorem, the
maximizer $\rho_i(Y)$ is smooth near zero and $\rho_i(0)=\rho_i^*$.
The matrix logarithms in \eqref{eq:60} are smooth on this block
near $\rho_i^*$ once we restrict the environment to its support.
The Hessian of the maximum of affine functions in \eqref{eq:71} is
positive semidefinite. Furthermore,
\begin{equation}\label{eq:72}
 \Lambda''(0)[Y,Y]
 =\int_0^1\Tr\sigma^s Y\sigma^{1-s}Y\,ds
\end{equation}
is positive for every nonzero $Y\in\mathcal Y$. Thus the Hessian
$H(p):=\sum_i p_i G_i''(0)$ is uniformly positive definite on
$\mathcal Y$ for all probability vectors $p$. Define
\begin{equation}\label{eq:73}
 D_p:=\sum_i p_i\N_i(\rho_i^*)-\sigma,\qquad
 b_p:=\sum_i p_i v_i,\qquad
 \gamma_p:=\sum_i p_i\bigl(\Cea(\N)-g_\sigma(\rho_i^*)\bigr).
\end{equation}
For $p$ near $\mathcal P$, let $Y(p)$ be the stationary point of
$\sum_i p_iG_i$ near zero. The state
$\rho(p):=\bigoplus_i p_i\rho_i(Y(p))$ maximizes the mutual
information among block-diagonal inputs with block probabilities $p$.
Uniformly for such $p$,
\begin{equation}\label{eq:74}
 \begin{aligned}
 Y(p)&=H(p)^{-1}D_p+O(\|D_p\|_2^2),\\
 I(\rho(p),\N)&=\Cea(\N)-\gamma_p
              -\tfrac12\langle D_p,H(p)^{-1}D_p\rangle+O(\|D_p\|_2^3).
 \end{aligned}
\end{equation}
Indeed, the gradient of $\sum_i p_iG_i$ at $Y$ is
$\sigma_Y-\sum_i p_i\N_i(\rho_i(Y))$ and equals $-D_p$ at zero.
The implicit function theorem gives $Y(p)$ and its expansion,
with uniformity by compactness of $\mathcal P$. For any
block-diagonal state $\rho=\bigoplus_i p_i\rho_i$ we have
\begin{equation}\label{eq:75}
 \sum_i p_iG_i(Y)-I(\rho,\N)=D(\N(\rho)\Vert\sigma_Y)
 +\sum_i p_i[G_i(Y)-g_{\sigma_Y}(\rho_i)].
\end{equation}
Both terms vanish at $Y=Y(p)$ and $\rho_i=\rho_i(Y(p))$. Thus
$\rho(p)$ attains the maximum for the given $p$ and has output
$\N(\rho(p))=\sigma_{Y(p)}$. Taylor expansion gives \eqref{eq:74}.

In the block-diagonal version of \eqref{eq:3}, restricting the
optimization to the states $\rho(p)$ changes the maximum by only
$O(1)$. Here and below, all maximizing sequences approach the
capacity-achieving set by compactness and boundedness of the variance.
In particular, $p$ approaches $\mathcal P$ and $\N(\rho)$ approaches
$\sigma$. With $u^2=\sum_i p_i\|\rho_i-\rho_i(Y(p))\|_2^2$,
\eqref{eq:75} bounds the mutual information loss below by $cu^2$,
since the strict local curvature and the compactness argument in
Lemma~\ref{res:6.1} are uniform for small $Y$. The change in standard
deviation is at most $Ku$. To verify this, take the direct sum of
the vectors
\begin{equation}\label{eq:76}
 \sqrt{p_i}\bigl(\ln\omega^{\rho_i}_{R_iB}
               -\ln(\rho_i^{\mathrm T}\otimes\N(\rho))\bigr)
               \sqrt{\omega^{\rho_i}_{R_iB}}
\end{equation}
in Hilbert--Schmidt space, and subtract $I(\rho,\N)$ times the
direct sum of $\sqrt{p_i}\sqrt{\omega^{\rho_i}_{R_iB}}$. The
resulting norm is $\sqrt{V(\rho,\N)}$. The unweighted vectors are
smooth near $\rho_i^*$ for $\N(\rho)$ near $\sigma$, since
\eqref{eq:7} gives a constant rank for $\omega^{\rho_i}_{R_iB}$
when $\rho_i$ is faithful. Uniform boundedness for arbitrary
$\rho_i$ follows from the boundedness of $x\ln^2 x$ on $[0,1]$ and
the marginal identity
$\|(\ln\rho_i^{\mathrm T}\otimes I)\sqrt{\omega^{\rho_i}_{R_iB}}\|_2^2
=\Tr\rho_i(\ln\rho_i)^2$.
Outside a fixed neighborhood this boundedness suffices for a bound by
a constant times the distance to $\rho_i(Y(p))$. Finally,
$\|\N(\rho)-\sigma_{Y(p)}\|_2\le Ku$, and the same estimates apply to
the mean by taking inner products. Thus the possible gain is at most
$\sup_{u\ge0}(-cnu^2+K_\varepsilon\sqrt n\,u)=O(1)$.

\subsection{The coefficient}\label{sec:7.2}

The polytope in \eqref{eq:69} satisfies the linear error bound
\begin{equation}\label{eq:77}
 \operatorname{dist}(p,\mathcal P)\le K(\gamma_p+\|D_p\|_2)
\end{equation}
for probability vectors $p$, by Hoffman's inequality~\cite{Hof52}
applied to $\gamma_p=0$ and $D_p=0$ on the simplex. Uniformly near
$\mathcal P$,
\begin{equation}\label{eq:78}
 V(\rho(p),\N)=b_p+O(\gamma_p+\|D_p\|_2^2+\|D_p\|_2 b_p).
\end{equation}
Indeed, $Y(p)=O(\|D_p\|_2)$. Each conditional variance changes by
$O(\|D_p\|_2)$ for $v_i>0$ and by $O(\|D_p\|_2^2)$ for $v_i=0$,
since it is the squared norm of a smooth centered vector. The total
weight of the positive-variance blocks is $O(b_p)$. The conditional
means are $\Cea(\N)+O(\|D_p\|_2)$ for $i\in J$, while the other blocks
have total mass $O(\gamma_p)$. The variance of the conditional means
is therefore $O(\|D_p\|_2^2+\gamma_p)$.

If $\varepsilon=1/2$, the optimization is immediate. If
$V_\varepsilon>0$, the positive part of
$(\sqrt{V(\rho(p),\N)}-\sqrt{V_\varepsilon})\Phi^{-1}(\varepsilon)$
is at most $K(\gamma_p+\|D_p\|_2)$ by \eqref{eq:77} and
\eqref{eq:78}. This follows by first bounding the corresponding
one-sided variance difference and using
$\sqrt{V(\rho(p),\N)}+\sqrt{V_\varepsilon}\ge\sqrt{V_\varepsilon}$.
By \eqref{eq:74} the gain after optimizing the two terms is $O(1)$.
If $\varepsilon<1/2$ and $V_-=0$, the variational maximum is exactly
$n\Cea(\N)$.

Suppose henceforth that $\varepsilon>1/2$ and $V_+=0$. Define
\begin{equation}\label{eq:79}
 \begin{aligned}
 \mathcal K&=\operatorname{cone}\{(\N_i(\rho_i^*)-\sigma,v_i):i\in J\},\\
 \Gamma_\varepsilon
 &=\max_{\substack{p_0\in\mathcal P\\(D,b)\in\mathcal K}}
 \left\{\sqrt b\,\Phi^{-1}(\varepsilon)
           -\tfrac12\langle D,H(p_0)^{-1}D\rangle\right\}.
 \end{aligned}
\end{equation}
The finitely generated cone is closed and contains no $(0,b)$ with
$b>0$, since normalizing its coefficients would contradict $V_+=0$.
Thus $b\le K\|D\|_2$ on the cone and the maximum is attained. It is
positive precisely when some active $v_i$ is positive, by scaling
the corresponding generator. If none is positive, $b_p=O(\gamma_p)$
and \eqref{eq:78} gives $V(\rho(p),\N)=O(\gamma_p+\|D_p\|_2^2)$.
The variational gain is again $O(1)$.

In the positive case the cone also gives a scalar form of the answer.
Let $\kappa$ be the minimum of $\tfrac12\langle D,H(p_0)^{-1}D\rangle$
for $p_0\in\mathcal P$, $(D,1)\in\mathcal K$. Then
\begin{equation}\label{eq:80}
 \Gamma_\varepsilon
 =\max_{b\ge0}\bigl(\sqrt b\,\Phi^{-1}(\varepsilon)-\kappa b^2\bigr)
 =\frac{3[\Phi^{-1}(\varepsilon)]^{4/3}}{4^{4/3}\kappa^{1/3}}.
\end{equation}
Given the single-use data, $\kappa$ is the value of a semidefinite
program. In real coordinates we minimize $u$ under the above linear
constraints and
$\bigl(\begin{smallmatrix}H(p_0)&D\\D^{\mathrm T}&2u\end{smallmatrix}\bigr)
\succeq0$.

\begin{proof}[Proof of Theorem~\ref{res:1.2} in the positive case]
Let $t=n^{-1/3}$. For a maximizing triple $(p_0,D,b)$ in
\eqref{eq:79}, write
$(D,b)=\sum_{i\in J}a_i(\N_i(\rho_i^*)-\sigma,v_i)$ with $a_i\ge0$
and set $a_i=0$ for $i\notin J$. Then $p=(1-t\sum_i a_i)p_0+ta$
is a probability vector for all large $n$, even if $p_0$ is on the
boundary. It satisfies $D_p=tD$, $b_p=tb$, and $\gamma_p=0$.
Equations \eqref{eq:74} and \eqref{eq:78} give
\begin{equation}\label{eq:81}
 nI(\rho(p),\N)+\sqrt{nV(\rho(p),\N)}\,\Phi^{-1}(\varepsilon)
 =n\Cea(\N)+t^{-1}\Gamma_\varepsilon+O(1)
\end{equation}
because $b>0$.

Conversely, by \eqref{eq:77}, $b_p=O(\gamma_p+\|D_p\|_2)$. Any
$p$ giving a nonnegative gain over $n\Cea(\N)$ satisfies
\begin{equation}\label{eq:82}
 cn(\gamma_p+\|D_p\|_2^2)\le K\sqrt{n(\gamma_p+\|D_p\|_2)}.
\end{equation}
Squaring and using
$\gamma_p+\|D_p\|_2=O(\sqrt{\gamma_p+\|D_p\|_2^2})$ gives
$\gamma_p=O(t^2)$ and $\|D_p\|_2=O(t)$. Take a nearest point
$p_0\in\mathcal P$, so $\|p-p_0\|=O(t)$. Put
$(D,b)=t^{-1}\sum_{i\in J}p_i(\N_i(\rho_i^*)-\sigma,v_i)$.
This pair is bounded and belongs to $\mathcal K$. Inactive blocks
contribute $O(t^2)$ to both $D_p$ and $b_p$. Since $n=t^{-3}$,
multiplying the gain by $t$ gives
\begin{equation}\label{eq:83}
 \frac{I(\rho(p),\N)-\Cea(\N)}{t^2}
 +\sqrt{\frac{V(\rho(p),\N)}{t}}\,\Phi^{-1}(\varepsilon)
 \le\sqrt{b+Kt}\,\Phi^{-1}(\varepsilon)
 -\tfrac12\langle D,H(p_0)^{-1}D\rangle+O(t).
\end{equation}
For a maximizing sequence, \eqref{eq:81} bounds the left side below
by $\Gamma_\varepsilon/2>0$ for all large $n$, so $b$ is bounded away
from zero. The right side is therefore at most
$\Gamma_\varepsilon+O(t)$ by \eqref{eq:79}. This proves the expansion
of the block-diagonal maximum up to $O(1)$. By the block restriction
following Theorem~\ref{res:1.1}, the unrestricted maximum differs
from it by at most $O(\ln n)$. Equation \eqref{eq:3} now gives
\eqref{eq:4}.
\end{proof}

\Needspace{7\baselineskip}
\section{When a bounded remainder suffices}\label{sec:8}

Among the active blocks in \eqref{eq:69}, let $Z:=\{i\in J:v_i=0\}$.
A single operator inequality applies to all blocks in $Z$ at every
blocklength.

\begin{boxproposition}[A bounded remainder]\label{res:8.1}
If $V_-=0$ and $0<\varepsilon<1/2$, then
\begin{equation}
 \ln\Mea(n,\varepsilon)=n\Cea(\N)+O(1).
 \label{eq:84}
\end{equation}
If $J=Z$, the conclusion holds for every $0<\varepsilon<1$.
Both conclusions extend to no-signalling assistance and the
Matthews--Wehner bound.
\end{boxproposition}

\begin{proof}
In either case there exists an optimal input with variance zero. Indeed,
if $J=Z$, every block-diagonal optimizer has this property. For the chosen
input, the information density is $\Cea(\N)$ almost surely. For $\Cea(\N)>0$,
apply the direct bound in \eqref{eq:15} to a repeated purification with
fixed $s>\ln(2/\varepsilon)$ and $M=\lfloor e^{n\Cea(\N)-2s}\rfloor$ for
large $n$. For $\Cea(\N)=0$ take one message.

\paragraph{Blocks with zero variance.}
For $i\in Z$, we have $g_\sigma(\rho_i^*)=\Cea(\N)$ and $v_i=0$.
By \eqref{eq:69}, the joint state $\omega^{\rho_i^*}_{R_iB}$ therefore satisfies
\begin{equation}
 \left(\ln\omega^{\rho_i^*}_{R_iB}
   -\ln\bigl((\rho_i^*)^{\mathrm T}\otimes\sigma\bigr)-\Cea(\N)I\right)
 \sqrt{\omega^{\rho_i^*}_{R_iB}}=0.
 \label{eq:85}
\end{equation}
Each eigenvector of $\omega^{\rho_i^*}_{R_iB}$ with eigenvalue $a>0$
is thus an eigenvector of $(\rho_i^*)^{\mathrm T}\otimes\sigma$ with
eigenvalue $e^{-\Cea(\N)}a$. Hence
$\omega^{\rho_i^*}_{R_iB}\le e^{\Cea(\N)}(\rho_i^*)^{\mathrm T}\otimes\sigma$.
Since $\rho_i^*$ is faithful by Lemma~\ref{res:6.1}, we can conjugate
both sides by $((\rho_i^*)^{\mathrm T})^{-1/2}\otimes I_B$.
Using \eqref{eq:7} gives
\begin{equation}
 J_{\N_i}\le e^{\Cea(\N)}I_{R_i}\otimes\sigma.
 \label{eq:86}
\end{equation}
Thus the map $X\mapsto e^{\Cea(\N)}(\Tr X)\sigma-\N_i(X)$ is completely
positive. The same comparison holds on any tensor product of these blocks,
with one factor $e^{\Cea(\N)}$ per site.

\paragraph{Testing on the remaining blocks.}
Let $\M$ be the restriction of $\N$ to $\bigoplus_{i\notin Z}A_i$,
provided this space is nonzero. Put $a=1/2$ if $J\ne Z$ and $a=0$
otherwise. For each $\eta>0$ there is a constant $K_\eta$ such that
for all $m\ge0$, all joint input states $\rho$ with an arbitrary
reference $R'$ and all effects $0\le T\le I$ on $R'B^m$,
\begin{equation}
 \Tr T(\id_{R'}\otimes\M^{\otimes m})(\rho)
 \le a+\eta+K_\eta e^{m\Cea(\N)}\Tr T(\rho_{R'}\otimes\sigma^{\otimes m}).
 \label{eq:87}
\end{equation}
For $m=0$ the two tested states coincide.

To prove the uniform bound for $m\ge1$, subtract $e^{m\Cea(\N)}$ times
the reference acceptance probability from the success probability and
maximize. Take $R=\bigoplus_{i\notin Z}R_i$ as the reference for one
use of $\M$. By purification and the Choi representation in
Appendix~\ref{sec:A}, the supremum equals
\begin{equation}
 \max_{\tau,F}\Tr\!\left[(J_{\M}^{\otimes m}
   -e^{m\Cea(\N)} I\otimes\sigma^{\otimes m})F\right],\qquad
 \tau\in\cD(R^m),\quad 0\le F\le\tau\otimes I .
 \label{eq:88}
\end{equation}
Indeed, any extension of the input can be obtained from its canonical
purification by a channel from $R^m$ to $R'$, which can be absorbed
into the effect. Averaging over permutations and over block phases
independently at each reference site leaves this program invariant.
The canonical purification for the averaged $\tau$, after the channel
isometry, belongs to the symmetric power of
$\bigoplus_{i\notin Z} R_i\otimes U_i A_i$.

For unit vectors $\Psi$ in this symmetric power, apply the testing
inequality \eqref{eq:143} in Appendix~\ref{sec:A} with
$\zeta=\sigma^{\otimes m}$, threshold $m\Cea(\N)$ and slack $\ln(m+1)$.
In the notation of \eqref{eq:140}, the program is at most
\begin{equation}
 \sup_\Psi\Pr_\Psi\{L_m^{\sigma^{\otimes m}}(\Psi)>
       m\Cea(\N)-\ln(m+1)\}+(m+1)^{-1}.
 \label{eq:89}
\end{equation}
We bound this tail by the fixed-observable version of
Proposition~\ref{res:3.1} at the end of Section~\ref{sec:5}. Take
$(X_1,X_2,X_3)=(R,B,E)$ and $(c_1,c_2,c_3)=(1,0,-1)$, with
$H=-\ln\sigma$ on $B$. This replaces $-\ln\Psi_{B^m}$ by
$-\ln\sigma^{\otimes m}$ in \eqref{eq:11}. For a one-site vector $v$,
the matching reference and input blocks give a block-diagonal input
$\bigoplus_{i\notin Z}p_i\rho_i$. By the Schmidt identity
\eqref{eq:14}, the mean and variance are
\begin{equation}
 f(v)=S(v_R)-S(v_E)-\Tr v_B\ln\sigma
     =\sum_{i\notin Z} p_i g_\sigma(\rho_i),\qquad
 w(v)=V(v_{RB}\Vert v_R\otimes\sigma).
 \label{eq:90}
\end{equation}
It suffices to consider $0<\eta<1-a$. We claim that for some $c>0$ and
all large $m$,
\begin{equation}
 \max_v\left\{m f(v)+\sqrt{m w(v)}\,\Phi^{-1}(1-a-\eta/2)\right\}
 \le m\Cea(\N)-c\sqrt m .
 \label{eq:91}
\end{equation}
If $a=0$, the maximum of $f$ is strictly below $\Cea(\N)$ and $w$ is
bounded. If $a=1/2$, the quantile is negative. Every maximizer of $f$
then uses only blocks in $J\setminus Z$, each at $\rho_i^*$. The
conditional means all equal $\Cea(\N)$, so
$w(v)=\sum_{i\in J\setminus Z}p_i v_i$ there and is bounded away from
zero. By continuity the same lower bound, up to a factor of two, holds
in a neighborhood of the maximizing set. On its complement $f$ is
bounded strictly below $\Cea(\N)$. This proves \eqref{eq:91}.

Even after adding the logarithmic allowance in \eqref{eq:13}, the
threshold on the left of \eqref{eq:91} is below
$m\Cea(\N)-\ln(m+1)$ for all large $m$. Taking the error parameter
$1-a-\eta/2$ in \eqref{eq:13} bounds the tail by $a+\eta/2$.
Thus \eqref{eq:87} holds for all sufficiently large $m$ with
$K_\eta=1$. For the finitely many smaller $m$ one can increase
$K_\eta$ by comparing $J_{\M}^{\otimes m}$ with the faithful
$I\otimes\sigma^{\otimes m}$.

\paragraph{Combining the blocks.}
Dephase an arbitrary input at each site across the $A_i$ and condition on
the block labels. This leaves the unconditional output and reference
marginal unchanged. In a given branch let $m$ count the sites outside
$Z$ and let $\mathcal L$ be the product channel on the remaining $n-m$
input systems, denoted collectively by $A_Z$. Write $\xi_{R'A_Z}$ for
their joint marginal with the original reference $R'$ in this branch.
Pull the final effect $T$ back through $\mathcal L^\dagger$ and include
$A_Z$ in the reference in \eqref{eq:87}. The success probability is
unchanged. By \eqref{eq:86}, the reference acceptance probability in
\eqref{eq:87} satisfies, up to a permutation of the output factors,
\begin{equation}
 \Tr T\!\left[(\id_{R'}\otimes\mathcal L)(\xi_{R'A_Z})
      \otimes\sigma^{\otimes m}\right]
 \le e^{(n-m)\Cea(\N)}\Tr T(\xi_{R'}\otimes\sigma^{\otimes n}).
 \label{eq:92}
\end{equation}
The resulting factor in \eqref{eq:87} is $e^{n\Cea(\N)}$ in every
branch. This also covers $m=0$, taking $a=0$ if $\M$ is absent.
Averaging over the labels and using the reference constraint in the
Matthews--Wehner program yields
\begin{equation}
 p_{\mathrm{MW}}(n,M)\le a+\eta+K_\eta e^{n\Cea(\N)}/M .
 \label{eq:93}
\end{equation}
Choosing $0<\eta<1-\varepsilon-a$ proves the upper bounds.
\end{proof}

\Needspace{7\baselineskip}
\section{Sharp asymptotics for exotic channels}\label{sec:9}

At a capacity-achieving distribution the information density can be constant
even though an unused input letter has positive variance and the same
divergence from the capacity-achieving output. Assigning a small probability
to such a letter increases the variance to first order while reducing the
mutual information only to second order. This is the mechanism behind
exotic channels~\cite{PPV10,Pol10}. For $\varepsilon>1/2$, an
$O(n^{1/3})$ bound and an example attaining this order were given
in~\cite[Theorems~45 and~51]{Pol10}. At $\varepsilon=1/2$, the correction
to the first-order term was bounded above by
$\tfrac12\ln n+O(1)$ in~\cite[Proposition~10(ii)]{TT13}.
We determine the coefficient of $n^{1/3}$ and the subsequent logarithmic
term, including the change of scale at $\varepsilon=1/2$. The same
estimates apply to a quantum channel that transmits a qubit perfectly on
a subspace.

\subsection{The coefficient and the three error regimes}

Let $W$ be a discrete memoryless channel with finite alphabets
$\mathcal X,\mathcal Y$ and rows $W_x$. We discard unused output letters
and view $W$ as the channel that measures in the input basis and prepares
the diagonal state $W_x$ on outcome $x$. Since the blocks are
one-dimensional, Section~\ref{sec:6} gives $\Cea(W)=\max_p I(p,W)$,
the ordinary classical capacity. For any maximizing distribution $p_0$,
the output $q=p_0W$ has full support and $D(W_x\Vert q)\le\Cea(W)$
for every $x$. In this setting \eqref{eq:64} becomes
\begin{equation}\label{eq:94}
 I(p,W)=\sum_x p(x)D(W_x\Vert q)-D(pW\Vert q).
\end{equation}
Thus all capacity-achieving distributions induce $q$. The active letters,
their variances and the set of optimal input distributions
in~\eqref{eq:69} specialize to
\begin{equation}\label{eq:95}
 J=\{x:D(W_x\Vert q)=\Cea(W)\},\qquad
 v_x=V(W_x\Vert q),\qquad
 \mathcal P=\{p:\supp p\subseteq J,\ pW=q\}.
\end{equation}
Here $p$ ranges over distributions on $\mathcal X$, and $V(W_x\Vert q)$
is the variance of $\ln(W_x(Y)/q(Y))$ under $W_x$. We call $W$ \emph{exotic}
if $V_+=\max_{p\in\mathcal P}\sum_xp(x)v_x=0$ but $v_x>0$ for some $x\in J$.

For real output vectors $d,e$ write $\langle d,e\rangle_q=\sum_y d(y)e(y)/q(y)$
and $\|d\|_q^2=\langle d,d\rangle_q$. For an exotic channel and
$1/2<\varepsilon<1$, \eqref{eq:79} becomes
\begin{equation}\label{eq:96}
 \begin{aligned}
 \mathcal K&=\operatorname{cone}\{(W_x-q,v_x):x\in J\},\\
 \Gamma_\varepsilon&=\max_{(d,b)\in\mathcal K}
 \left\{\sqrt b\,\Phi^{-1}(\varepsilon)-\tfrac12\|d\|_q^2\right\}.
 \end{aligned}
\end{equation}
Here $d$ is the diagonal of the perturbation $D$ in~\eqref{eq:79}, and $q$
is the diagonal of $\sigma$. Each input block contains a single state
in~\eqref{eq:71}. The Hessian of $\Lambda$ at zero preserves the diagonal
subspace and acts there by multiplication by $q$ on $q$-centered vectors.
Its inverse therefore gives the quadratic form $\|d\|_q^2$ for $\sum_y d(y)=0$.

\begin{boxtheorem}[Exotic channels]\label{res:9.1}
Let $W$ be exotic. For every fixed $\varepsilon\in(0,1)$,
\begin{equation}\label{eq:97}
 \ln\Mea(n,\varepsilon)=n\Cea(W)+
 \begin{cases}
 O(1) & 0<\varepsilon<1/2,\\
 \tfrac14\ln n+O(1) & \varepsilon=1/2,\\
 \Gamma_\varepsilon n^{1/3}+\tfrac13\ln n+O(1) & 1/2<\varepsilon<1.
 \end{cases}
\end{equation}
The same expansion holds for ordinary coding under average error,
no-signalling assistance and the Matthews--Wehner bound.
For every $1/2<\varepsilon<1$ the maximum in~\eqref{eq:96}
is attained and strictly positive.
\end{boxtheorem}

\paragraph{The optimizing direction.}
The argument following~\eqref{eq:79} proves attainment and strict positivity
in~\eqref{eq:96}, since $V_+=0$ and some $x\in J$ has $v_x>0$.
For $1/2<\varepsilon<1$, fix a maximizing pair $(d,b)$ and put
$\lambda=\Phi^{-1}(\varepsilon)/(2\sqrt b)$. Differentiating along each
generator and along the ray through $(d,b)$ gives
\begin{equation}\label{eq:98}
 \langle d,W_x-q\rangle_q\ge\lambda v_x\quad(x\in J),\qquad
 \|d\|_q^2=\lambda b,\qquad
 \Gamma_\varepsilon=\tfrac12\|d\|_q^2+\frac{[\Phi^{-1}(\varepsilon)]^2}{4\lambda}.
\end{equation}
The first inequality will give a single reference distribution valid for
every input sequence.

\subsection{Converse by a tilted output distribution}

Dephasing both variables in the Matthews--Wehner program~\eqref{eq:9}
preserves its objective and constraints. With $\boldsymbol{x}\in\mathcal X^n$
and $\boldsymbol{y}\in\mathcal Y^n$, the objective becomes
$\sum_{\boldsymbol{x},\boldsymbol{y}} W^n(\boldsymbol{y}\mid\boldsymbol{x})
f_{\boldsymbol{x}\boldsymbol{y}}$ subject to
\begin{equation}\label{eq:99}
 0\le f_{\boldsymbol{x}\boldsymbol{y}}\le\tau_{\boldsymbol{x}},\qquad
 \sum_{\boldsymbol{x}}\tau_{\boldsymbol{x}}=1,\qquad
 \sum_{\boldsymbol{x}}f_{\boldsymbol{x}\boldsymbol{y}}\le 1/M
 \quad\text{for every }\boldsymbol{y}.
\end{equation}
For any strictly positive distribution $Q$ on $\mathcal Y^n$ and
$0<\delta<1$, applying the first constraint on the event below and
the last constraint on its complement gives
\begin{equation}\label{eq:100}
 p_{\mathrm{MW}}(n,M)\le
 \max_{\boldsymbol{x}}\Pr_{W^n(\cdot\mid\boldsymbol{x})}
 \left\{\ln\frac{W^n(\boldsymbol{Y}\mid\boldsymbol{x})}{Q(\boldsymbol{Y})}
 \ge\ln(M\delta)\right\}+\delta.
\end{equation}

We record a uniform consequence of the Berry--Esseen theorem. Let $S$ be
a sum of independent random variables whose centered summands are uniformly
bounded. For fixed $0<\varepsilon<1$ there are constants $c,B>0$ such that
for all sufficiently small $\delta>0$,
\begin{equation}\label{eq:101}
 \Pr\{S\ge\mathbb E S+(\Phi^{-1}(\varepsilon)+c\delta)\sqrt{\Var(S)}+B\}
 \le 1-\varepsilon-2\delta.
\end{equation}
Indeed, the sum of the absolute centered third moments is at most a constant
times $\Var(S)$. For positive variance the normal approximation error is
therefore at most $K/\sqrt{\Var(S)}$. Let $m>0$ be the minimum of the
standard normal density on $[\Phi^{-1}(\varepsilon),\Phi^{-1}(\varepsilon)+2]$.
Choose $mc>2$ and $mB_0>K$. For $\Var(S)\ge B_0^2$, use the normal
approximation at $\Phi^{-1}(\varepsilon)+c\delta+B_0/\sqrt{\Var(S)}$,
taking left limits for atoms. For $\Var(S)<B_0^2$, increasing $B\ge B_0$
suffices by Chebyshev's inequality.

Suppose first that $\varepsilon\ge1/2$. For $\varepsilon>1/2$ use the
maximizing pair $(d,b)$ and $\lambda$ from~\eqref{eq:98} at the prescribed
error. At $\varepsilon=1/2$ take these three quantities from~\eqref{eq:98}
at error $3/4$. Only the first inequality and $\lambda>0$ are needed in
this case. We evaluate~\eqref{eq:101} at the prescribed error in both
cases and choose
\begin{equation}\label{eq:102}
 t=\begin{cases}
 n^{-1/3}&\varepsilon>1/2,\\
 n^{-1/2}&\varepsilon=1/2,
 \end{cases}
 \qquad \delta=(nt)^{-1/2}.
\end{equation}
Using the log partition function in~\eqref{eq:71} on the diagonal perturbation
$td/q$ (entrywise division), define the tilted distribution
\begin{equation}\label{eq:103}
 \begin{aligned}
 q_t(y)&=q(y)\exp\{td(y)/q(y)-\Lambda(td/q)\},\\
 \Lambda(td/q)&=\ln\sum_y q(y)e^{td(y)/q(y)}
 =\tfrac12t^2\|d\|_q^2+O(t^3).
 \end{aligned}
\end{equation}
Here $\sum_y d(y)=0$. The tilt gives the same normalization term for
every row. By~\eqref{eq:98} and the strict divergence gap outside $J$,
for all sufficiently small $t$ and every $x$,
\begin{equation}\label{eq:104}
 \begin{aligned}
 D(W_x\Vert q_t)&\le\Cea(W)+\Lambda(td/q)-t\lambda v_x,\\
 V(W_x\Vert q_t)&\le(1+Kt)v_x+Kt^2.
 \end{aligned}
\end{equation}
The second bound follows by expanding the variance of $\ln(W_x/q)-td/q$.
Its covariance term vanishes if $v_x=0$, and there are only finitely many
positive $v_x$.

With $Q=q_t^{\otimes n}$ in~\eqref{eq:100}, the log-likelihood ratio $S$
for each input sequence $\boldsymbol{x}$ is a sum of independent variables
bounded on their supports. Its mean and variance satisfy
\begin{equation}\label{eq:105}
 \mathbb E S\le n\Cea(W)+n\Lambda(td/q)-t\lambda\sum_i v_{x_i},
 \qquad \Var(S)\le(1+Kt)\sum_i v_{x_i}+Knt^2.
\end{equation}
Eliminating $\sum_i v_{x_i}$ and completing the square in the standard
deviation gives
\begin{equation}\label{eq:106}
 \mathbb E S+(\Phi^{-1}(\varepsilon)+c\delta)\sqrt{\Var(S)}
 \le n\Cea(W)+n\Lambda(td/q)+O(nt^3)
 +\frac{(1+Kt)(\Phi^{-1}(\varepsilon)+c\delta)^2}{4t\lambda}.
\end{equation}
For $\varepsilon>1/2$ we have $\delta=t$ and $nt^2=1/t$, so by
\eqref{eq:98} and~\eqref{eq:103} the right side of~\eqref{eq:106} is at
most $n\Cea(W)+\Gamma_\varepsilon n^{1/3}+O(1)$. For $\varepsilon=1/2$
we have $\Phi^{-1}(1/2)=0$, $nt^2=1$ and $\delta^2=t$, giving
$n\Cea(W)+O(1)$. Equations~\eqref{eq:100} and~\eqref{eq:101} now give
the upper bounds in~\eqref{eq:97}, with the logarithmic terms coming from
$-\ln\delta$. If $\varepsilon<1/2$, take $Q=q^{\otimes n}$ and a sufficiently
small fixed $\delta$ such that $\Phi^{-1}(\varepsilon)+c\delta<0$.
Since $\mathbb E S\le n\Cea(W)$, the upper bound is $n\Cea(W)+O(1)$.

\subsection{Achievability by varying the input distribution}

For $\varepsilon\ge1/2$ we use ordinary random coding with the scales
in~\eqref{eq:102} and the maximizing pair $(d,b)$ from the converse
(chosen at error $3/4$ when $\varepsilon=1/2$).
Write $(d,b)=\sum_{x\in J}a_x(W_x-q,v_x)$ with $a_x\ge0$, and set
$a_x=0$ outside $J$. For any $p_0\in\mathcal P$, take
\begin{equation}\label{eq:107}
 p_t=(1-t\textstyle\sum_x a_x)p_0+ta,\qquad p_tW=q+td.
\end{equation}
This output distribution agrees with the tilted distribution $q_t$
in~\eqref{eq:103} to first order in $t$.

Under $p_t(x)W_x(y)$ let $i_t(x,y)=\ln(W_x(y)/(p_tW)(y))$.
The log-likelihood ratio $\ln(W_x(y)/q(y))$ equals $\Cea(W)$ on the
support of $p_0(x)W_x(y)$ and has mean $\Cea(W)$ under each $W_x$
with $x\in J$. Hence
\begin{equation}\label{eq:108}
 \mathbb E i_t=\Cea(W)-\tfrac12t^2\|d\|_q^2+O(t^3),\qquad
 \Var(i_t)=tb+O(t^2).
\end{equation}
The mean follows from~\eqref{eq:94}. For the variance, the unperturbed
log-likelihood ratio has variance $tb$ and differs from $\Cea(W)$ only
on a set of probability $O(t)$. Subtracting the uniformly $O(t)$
term $\ln((p_tW)/q)$ changes the variance by $O(t^2)$.

Write $S=\sum_{j=1}^n i_t(X_j,Y_j)$ for independent input-output pairs.
By~\eqref{eq:108} its standard deviation is of order $1/\delta$ and
\begin{equation}\label{eq:109}
 \mathbb E S+\Phi^{-1}(\varepsilon)\sqrt{\Var(S)}
 =\begin{cases}
 n\Cea(W)+\Gamma_\varepsilon n^{1/3}+O(1)&\varepsilon>1/2,\\
 n\Cea(W)+O(1)&\varepsilon=1/2.
 \end{cases}
\end{equation}

To recover the logarithmic term we also need a concentration estimate under
the posterior distribution of the input. Uniformly in $y$, the conditional
mean $\mathbb E[i_t\mid Y=y]$ is $\Cea(W)+O(t)$ and
$\Var(i_t\mid Y=y)=O(t)$, since $(p_tW)(y)$ is bounded away from zero and
the new letters have total mass $O(t)$. The law of total variance gives
$\mathbb E[\Var(i_t\mid Y)]=tb+O(t^2)$. By conditional independence,
$\Var(S\mid\boldsymbol{Y})$ is a sum of $n$ independent copies of
$\Var(i_t\mid Y)$. Applying Hoeffding's inequality after dividing each
term by $t$ gives
\begin{equation}\label{eq:110}
 \Pr\{\Var(S\mid\boldsymbol{Y})<ntb/2\}\le e^{-c_1 n}
\end{equation}
for some $c_1>0$. For every output sequence outside this exceptional set,
the conditional law of $S$ is that of a sum of independent bounded variables
of total variance at least $ntb/2$. Thus Berry--Esseen bounds the probability
of any interval of length one by $K\delta$, both under each of these
conditional laws and under the unconditional law of $S$.

For such an output $\boldsymbol{y}$, an independent competing codeword
$\overline{\boldsymbol{X}}\sim p_t^{\otimes n}$ and a threshold $z\in\mathbb R$,
changing measure to the posterior gives
\begin{equation}\label{eq:111}
 \begin{aligned}
 \Pr\left\{\sum_j i_t(\overline X_j,y_j)\ge z\right\}
 &=\mathbb E\left[e^{-S}\mathbf 1_{\{S\ge z\}}\mid
       \boldsymbol{Y}=\boldsymbol{y}\right]\\
 &\le K'\delta e^{-z}.
 \end{aligned}
\end{equation}
The bound follows by summing over unit intervals starting at $z$.
A competing word with zero likelihood has score $-\infty$ and never
enters this event. Drawing $M$ independent codewords and using
maximum-likelihood decoding, the random-coding union bound~\cite{PPV10}
and~\eqref{eq:111} give an expected average error of at most
\begin{equation}\label{eq:112}
 e^{-c_1 n}+\mathbb E\min\{1,K'M\delta e^{-S}\}
 \le \Pr\{S\le\ln(K'M\delta)\}+O(\delta),
\end{equation}
where the last estimate uses the unconditional interval bound.
The Berry--Esseen error is $O(\delta)$ and the normal density at
$\Phi^{-1}(\varepsilon)$ is positive. Hence it suffices to take
$\ln(K'M\delta)$ below the left side of~\eqref{eq:109} by a sufficiently
large constant, with $M$ rounded down to an integer. This proves the
two lower bounds. For $\varepsilon<1/2$, using $p_0$ alone makes
$S=n\Cea(W)$ almost surely. The posterior identity in~\eqref{eq:111}
bounds the probability of a competing word with score at least $n\Cea(W)$
by $e^{-n\Cea(W)}$. Taking $M=\lfloor\varepsilon e^{n\Cea(W)}\rfloor$
for large $n$ suffices. This completes the proof of
Theorem~\ref{res:9.1}.\qed

\subsection{A quantum channel with a noiseless qubit subspace}

Choose $p\in(0,1/2)$ such that $-p\ln p-(1-p)\ln(1-p)=\tfrac12\ln 2$.
The channel $\N$ measures a control qubit in the computational basis and
acts on a data qubit. Given the control outcome $x$, it draws a flag $y$
and a phase error $g$ according to $P_x(y,g)$. It returns the flag and
applies $Z^g$ to the data qubit. For $x=0$, the flag is uniform and $g=0$
with certainty. For $x=1$, $y$ and $g$ are independent Bernoulli variables
with parameter $p$. The restriction to $x=0$ transmits a qubit perfectly,
so $\N$ is not entanglement breaking.

\begin{boxproposition}[Flagged qubit channel]\label{res:9.2}
For the flagged channel $\N$, the logarithms of the three message sizes
in Theorem~\ref{res:1.2} have the expansion~\eqref{eq:97} with
$\Cea(\N)=\ln4$ and, for $\varepsilon>1/2$, coefficient
\begin{equation}\label{eq:113}
 \Gamma_\varepsilon(\N)=\max_{a\ge0}
 \left\{\sqrt{2ap(1-p)}\ln\frac{1-p}{p}\,\Phi^{-1}(\varepsilon)
 -\tfrac12a^2(1-2p)^2\right\}.
\end{equation}
\end{boxproposition}

\begin{proof}
Write $G=\mathbb Z_2^2$ for the Pauli labels, with $(0,g)$ denoting
$Z^g$. Consider the classical channel $W$ with input $(x,k)$, $k\in G$,
and output $(y,k+(0,g))$, where $(y,g)$ is drawn from $P_x$.
Dense coding implements $W$ with one use of $\N$ and a Bell pair.
We next show that at every blocklength the Matthews--Wehner bound for
$\N$ is at most that for $W$.

Let $U_j$ denote the $n$-qubit Pauli with label $j\in G^n$.
Let $\Pi_j$ be the normalized Bell projector obtained by applying $U_j$
to the second half of a maximally entangled state of Schmidt rank $2^n$.
Write $P_{\boldsymbol{x}}(\boldsymbol{y},j)$ for the conditional law of the
flag and Pauli label, including zero probabilities for unused labels.
After grouping the control and flag registers, the corresponding Choi
block of $\N^{\otimes n}$ is $2^n\sum_j P_{\boldsymbol{x}}(\boldsymbol{y},j)\Pi_j$.
In the Matthews--Wehner program we may dephase the two classical
registers and average over $\overline U_\ell\otimes U_\ell$ on the
data reference and output. The averaging leaves each Bell projector
invariant and removes the off-diagonal Bell entries, since the Bell
vectors transform by distinct Pauli commutation characters. On the
reference alone it replaces each control block by a multiple of the
identity. Thus the reference blocks are $\tau_{\boldsymbol{x}} I/2^n$
for a distribution $(\tau_{\boldsymbol{x}})_{\boldsymbol{x}}$, and each
test block has the form $\sum_j f_{\boldsymbol{x}\boldsymbol{y}j}\Pi_j$.
Using $\Tr_R\Pi_j=I/2^n$ on the data registers gives the constraints
and objective
\begin{equation}\label{eq:114}
 0\le f_{\boldsymbol{x}\boldsymbol{y}j}\le\tau_{\boldsymbol{x}}/2^n,
 \qquad\sum_{\boldsymbol{x},j} f_{\boldsymbol{x}\boldsymbol{y}j}\le 2^n/M,
 \qquad 2^n\sum_{\boldsymbol{x},\boldsymbol{y},j}
 P_{\boldsymbol{x}}(\boldsymbol{y},j)f_{\boldsymbol{x}\boldsymbol{y}j}.
\end{equation}
For the classical program~\eqref{eq:99} of $W^n$ take
$\tau_{\boldsymbol{x},k}^{\mathrm{cl}}=\tau_{\boldsymbol{x}}/4^n$
and $f^{\mathrm{cl}}_{(\boldsymbol{x},k),(\boldsymbol{y},\ell)}
=f_{\boldsymbol{x}\boldsymbol{y},\ell-k}/2^n$ for $k,\ell\in G^n$.
Since $|G^n|=4^n$, this is feasible and has the objective in~\eqref{eq:114}.

Finally take $q$ uniform on the eight classical outputs. All rows have
entropy $\ln 2$, hence divergence $\ln 4$ from $q$. The uniform
distribution over $k$ at $x=0$ induces $q$ and achieves capacity.
Every capacity-achieving input distribution for $W$ must induce a uniform
flag. Since $p\ne 1/2$, this forces $x=0$ almost surely. These rows have
variance zero, while the $x=1$ rows have the same positive variance
$2p(1-p)\ln^2((1-p)/p)$. Thus $W$ is exotic.

For total coefficient $a$ on $x=1$ in~\eqref{eq:96}, we have $b=av_{(1,k)}$
for any $k\in G$, and the marginal of $d$ on the flag is
$a(1/2-p,p-1/2)$. By Cauchy--Schwarz, $\|d\|_q^2\ge a^2(1-2p)^2$,
with equality by taking the $x=1$ coefficients uniform in $k$ and all
others zero. This proves~\eqref{eq:113}. The ordinary lower and
Matthews--Wehner upper bounds of Theorem~\ref{res:9.1} now give the
claim. Comparing with~\eqref{eq:4} gives $\Cea(\N)=\Cea(W)=\ln4$
and $\Gamma_\varepsilon(\N)=\Gamma_\varepsilon(W)$.
\end{proof}

\Needspace{7\baselineskip}
\section{A third-order dichotomy for covariant channels}\label{sec:10}

In this section we determine the logarithmic correction for a class of
covariant channels. The criterion involves a measurement on the output
alone. If the measurement can identify the value of the information
density exactly, the logarithmic correction vanishes. Otherwise the
correction is $\tfrac12\ln n$.

\subsection{The measurement on the output}

Fix an input $\rho\in\cD(A)$ and consider the joint output
$\omega^\rho_{RB}$ in \eqref{eq:1}. Restrict $R$ and $B$ to their
marginal supports. Suppose that
$[\omega^\rho_{RB},\omega^\rho_R\otimes\omega^\rho_B]=0$. Write
\begin{equation}\label{eq:115}
 \omega^\rho_{RB}=\sum_\ell e^\ell
    (\omega^\rho_R\otimes\omega^\rho_B)P_\ell,\qquad
 E_\ell=e^\ell\Tr_R[(\omega^\rho_R\otimes I_B)P_\ell],\qquad
 p_\ell=\Tr\omega^\rho_{RB}P_\ell.
\end{equation}
Here $P_\ell$ is the spectral projection of
$\ln\omega^\rho_{RB}-\ln(\omega^\rho_R\otimes\omega^\rho_B)$ for the
value $\ell$ on $\supp\omega^\rho_{RB}$, extended by zero on its
orthogonal complement. In particular, $\sum_\ell P_\ell$ is the support
projection of $\omega^\rho_{RB}$.

Each $E_\ell$ is positive by cyclicity of the partial trace on $R$.
Since $P_\ell$ commutes with $\omega^\rho_R\otimes\omega^\rho_B$,
tracing $\omega^\rho_{RB}P_\ell$ over $R$ gives
\begin{equation}\label{eq:116}
 \Tr_R(\omega^\rho_{RB}P_\ell)=\omega^\rho_B E_\ell=E_\ell\omega^\rho_B,
 \qquad \sum_\ell E_\ell=I_B,\qquad p_\ell=\Tr\omega^\rho_B E_\ell.
\end{equation}
Thus $(E_\ell)_\ell$ is a positive operator-valued measure. Define a
pair of real random variables $(X,Y)$ by
\begin{equation}\label{eq:117}
 \Pr\{X=\ell,Y=h\}=\Tr\omega^\rho_B E_\ell E_h.
\end{equation}
Indeed, $\Tr[(\omega^\rho_B E_\ell)E_h]\ge0$, and both marginals are
$(p_\ell)_\ell$. The distribution is symmetric even if the effects
$E_\ell$ fail to commute with each other. By \eqref{eq:1},
\begin{equation}\label{eq:118}
 \mathbb E X=I(\rho,\N),\qquad \Var(X)=V(\rho,\N),\qquad
 \Delta:=\tfrac12\mathbb E(X-Y)^2.
\end{equation}
In particular,
\begin{equation}\label{eq:119}
 V(\rho,\N)-\Delta=\Cov(X,Y)
 =\Tr\omega^\rho_B\left(\sum_\ell(\ell-\mathbb E X)E_\ell\right)^2
 \ge0.
\end{equation}
Thus $0\le\Delta\le V(\rho,\N)$, and the covariance matrix of $(X,Y)$
is nonsingular precisely when $\Delta>0$. Moreover, $\Delta=0$ if and
only if the $E_\ell$ are mutually orthogonal projections. In fact, when
$\Delta=0$,
\begin{equation}\label{eq:120}
 \Tr\omega^\rho_B(E_\ell-E_\ell^2)
 =\sum_{h\ne\ell}\Pr\{X=\ell,Y=h\}=0
\end{equation}
for each $\ell$. Faithfulness of $\omega^\rho_B$ and $0\le E_\ell\le I$
imply $E_\ell^2=E_\ell$. Projections summing to the identity are
mutually orthogonal. The converse follows from \eqref{eq:117}.
Conditioned on the score $\ell$, the output state is
$\omega^\rho_B E_\ell/p_\ell$. These states have pairwise orthogonal
supports exactly in the projection case.

Suppose a compact group acts by unitary representations $U_g$ on $A$
and $V_g$ on $B$ with
$\N(U_g ZU_g^\dagger)=V_g\N(Z)V_g^\dagger$ for every $g$ and $Z$.

\begin{boxtheorem}[Third-order dichotomy]\label{res:10.1}
Suppose the input representation is irreducible. Take $\rho=I_A/|A|$
with its canonical purification and assume that the normalized Choi
state $\omega^\rho_{RB}=J_{\N}/|A|$ commutes with
$\omega^\rho_R\otimes\omega^\rho_B$. Then $\Cea(\N)=I(\rho,\N)$ and
$V_-=V_+=V(\rho,\N)$. For every fixed $\varepsilon\in(0,1)$,
\begin{equation}\label{eq:121}
 \ln\Mea(n,\varepsilon)
 =n\Cea(\N)+\sqrt{nV_\varepsilon}\,\Phi^{-1}(\varepsilon)
   +\tfrac12\mathbf 1_{\{\Delta>0\}}\ln n+O(1),
\end{equation}
where $\Delta$ is defined by \eqref{eq:115}--\eqref{eq:118} for the
normalized Choi state. The same expansion holds for no-signalling
assistance and for the Matthews--Wehner bound.
\end{boxtheorem}

For a classical channel $W$ with a uniform input $X_0$ and output $Z$
of law $q$, let $L=\ln[W(Z\mid X_0)/q(Z)]$. The diagonal entry of
$E_\ell$ at $z$ is $\Pr\{L=\ell\mid Z=z\}$. Thus \eqref{eq:117}
describes two conditionally independent copies of $L$ given $Z$, and
\eqref{eq:118} gives $\Delta=\mathbb E[\Var(L\mid Z)]$. In particular,
$\Delta=0$ precisely when all positive entries in each output column
of $W$ are equal. This is the singularity condition underlying the
third-order dichotomy for symmetric classical channels
\cite[Definition~3 and Theorem~1]{AW13}.

\subsection{Sequential decoding in decreasing order of the log-likelihood ratio}

The direct bound uses only the commutation assumption for the chosen
input. Let $(X_n,Y_n)$ denote the sum of $n$ independent copies of the
pair in \eqref{eq:117}. For any $x$ let $P_x^{(n)}$ be the sum of the
product projections $P_{\ell_1}\otimes\cdots\otimes P_{\ell_n}$ over
$\sum_i\ell_i=x$. Define $E_x^{(n)}$ by the same rule with the effects
$E_\ell$. These operators satisfy the $n$-copy versions of
\eqref{eq:115} and \eqref{eq:116}.

\begin{boxlemma}[A bound in terms of two log-likelihood ratios]\label{res:10.2}
For any input $\rho$ with
$[\omega^\rho_{RB},\omega^\rho_R\otimes\omega^\rho_B]=0$, any integer
$M\ge1$ and any $t\in\mathbb R$, there is an entanglement-assisted
code of size $M$ with maximal error at most
\begin{equation}\label{eq:122}
 \Pr\{X_n<t\}
 +4(M-1)\mathbb E\bigl[e^{-Y_n}\mathbf 1_{\{t\le X_n\le Y_n\}}\bigr].
\end{equation}
\end{boxlemma}

\begin{proof}
We use the quantum union bound~\cite{Gao15}. For a positive operator
$\theta$ and projections $Q_1,\ldots,Q_s$,
\begin{equation}\label{eq:123}
 \Tr\theta-\Tr(Q_s\cdots Q_1\theta Q_1\cdots Q_s)
 \le4\sum_{i=1}^s\Tr\theta(I-Q_i).
\end{equation}
For completeness, we recall the proof in~\cite{OV21}. By linearity it
suffices to take $\theta=|u\rangle\langle u|$ with $\|u\|=1$. Put
$u_0=u$ and $u_i=Q_i u_{i-1}$. Orthogonality gives
$b=1-\|u_s\|^2=\sum_i\|u_{i-1}-u_i\|^2$. Hence
\begin{equation}\label{eq:124}
 \frac b2\le1-\operatorname{Re}\langle u|u_s\rangle
 =\sum_i\operatorname{Re}\langle (I-Q_i)u|u_{i-1}-u_i\rangle
 \le\sqrt{b\sum_i\|(I-Q_i)u\|^2},
\end{equation}
which proves \eqref{eq:123}.

The sender and receiver share $M$ copies of $(\phi^\rho_{RA})^{\otimes n}$.
To send message $m$, the sender transmits the input block at position
$m$. The receiver then holds $(\omega^\rho_{RB})^{\otimes n}$ on
$R_m^n B^n$ and independent copies of $(\omega^\rho_R)^{\otimes n}$ on
all other reference blocks. For each position $j$ and value $y\ge t$,
the receiver tests the projection $P_y^{(n)}$ on $R_j^n B^n$. The tests
are ordered by decreasing $y$, with ties broken arbitrarily. The
receiver outputs the first accepted position and assigns an arbitrary
message if all tests reject.

By commutation the true state on $R_m^n B^n$ decomposes into the
positive summands $(\omega^\rho_{RB})^{\otimes n}P_x^{(n)}$. For $x<t$
we charge the entire trace of the summand to the error. For $x\ge t$,
we apply \eqref{eq:123} to the summand with the other references
appended. The desired sequence consists of rejections up to the test
$(m,x)$ and acceptance at that test. All contributions to the
right-hand side from position $m$ vanish by orthogonality. For any
competitor $j\ne m$ the contribution before the factor four at score
$y$ is
\begin{equation}\label{eq:125}
\begin{aligned}
 \Tr\bigl[\bigl((\omega^\rho_R)^{\otimes n}
 \otimes(\omega^\rho_B)^{\otimes n}E_x^{(n)}\bigr)P_y^{(n)}\bigr]
 &=e^{-y}\Tr(\omega^\rho_B)^{\otimes n}E_x^{(n)}E_y^{(n)}\\
 &=e^{-y}\Pr\{X_n=x,Y_n=y\}.
\end{aligned}
\end{equation}
The first equality uses \eqref{eq:115} and \eqref{eq:116}. The second
follows by expanding both sums over product effects. Every earlier test
has $y\ge x$. Summing over $x$, the earlier scores and all competing
positions gives \eqref{eq:122} for each $m$.
\end{proof}

\subsection{Local concentration and achievability}

For $V(\rho,\N)>0$, the factor $e^{-Y_n}$ in \eqref{eq:122} makes the
contribution near the threshold decisive. When $\Delta>0$, the
probability that both scores lie in a fixed bounded interval is
$O(n^{-1})$. When $\Delta=0$ the scores coincide and the bound is
$O(n^{-1/2})$.

\begin{boxlemma}[Local concentration]\label{res:10.3}
Let $Z$ be a finitely supported random vector in $\mathbb R^k$ with
positive definite covariance matrix, and let $S_n$ be the sum of $n$
independent copies. Then
\begin{equation}\label{eq:126}
 \sup_{y\in\mathbb R^k}\Pr\{S_n\in y+[0,1]^k\}=O(n^{-k/2}).
\end{equation}
\end{boxlemma}

\begin{proof}
For $\varphi(u)=\mathbb E e^{\mathrm{i}u\cdot Z}$, Taylor expansion of
$|\varphi(u)|^2$ at zero gives $|\varphi(u)|\le e^{-c\|u\|^2}$ on
$[-2a,2a]^k$ for some $c>0$ and $0<a<1$. The function
\begin{equation}\label{eq:127}
 f(x)=\prod_{i=1}^k\left(\frac{\sin(ax_i)}{ax_i}\right)^2
\end{equation}
is bounded below by a positive constant on $[0,1]^k$, with the
continuous extension at zero. It is the characteristic function of the
sum of two independent uniform vectors on $[-a,a]^k$. Their sum has a
bounded density $g$ supported on $[-2a,2a]^k$. Consequently,
\begin{equation}\label{eq:128}
 \mathbb E f(S_n-y)
 \le\int g(u)|\varphi(u)|^n\,\mathrm{d}u
 \le\|g\|_\infty\int_{\mathbb R^k} e^{-cn\|u\|^2}\,\mathrm{d}u
 =O(n^{-k/2}).
\end{equation}
This proves \eqref{eq:126} uniformly in $y$.
\end{proof}

\paragraph{Direct part of Theorem~\ref{res:10.1}.}
Take the canonical purification of $\rho=I_A/|A|$, so that
$\omega^\rho_{RB}=J_{\N}/|A|$. We first derive the lower bound using
this input. The mean and variance of $X$ are $I(\rho,\N)$ and
$V(\rho,\N)$ by \eqref{eq:118}. If $V(\rho,\N)>0$, then uniformly in $t$,
\begin{equation}\label{eq:129}
 \mathbb E\bigl[e^{-Y_n}\mathbf 1_{\{t\le X_n\le Y_n\}}\bigr]
 \le Ke^{-t}\begin{cases}
 n^{-1} & \Delta>0,\\
 n^{-1/2} & \Delta=0
 \end{cases}
\end{equation}
for a constant $K$. Indeed, restrict $Y_n$ to $[t+j,t+j+1)$ with
integer $j\ge0$. If $\Delta>0$, the event also requires
$X_n\in[t,t+j+1)$, so $j+1$ unit squares suffice. By
Lemma~\ref{res:10.3} with $k=2$, their total probability is
$O((j+1)/n)$. If $\Delta=0$, apply the lemma in dimension one to
$Y_n=X_n$. Summing with weights $e^{-t-j}$ proves \eqref{eq:129}.

Take $t=nI(\rho,\N)+\sqrt{nV(\rho,\N)}\,\Phi^{-1}(\varepsilon)-c$
for a fixed $c>0$. Here $I(\rho,\N)>0$ since $V(\rho,\N)>0$.
Choose $M=\lfloor e^t\sqrt n\rfloor$ if $\Delta>0$ and
$M=\lfloor e^t\rfloor$ if $\Delta=0$. By \eqref{eq:129}, the second
term in \eqref{eq:122} is at most $4K/\sqrt n$. For sufficiently large
fixed $c$, the Berry--Esseen theorem gives
$\Pr\{X_n<t\}\le\varepsilon-4K/\sqrt n$ for all large $n$. This follows
from the strict positivity of the standard normal density at
$\Phi^{-1}(\varepsilon)$. This gives the lower bound for the chosen
input. If $V(\rho,\N)=0$, then $X_n=Y_n=nI(\rho,\N)$ almost surely.
Taking $t=nI(\rho,\N)$ and $M=1+\lfloor\varepsilon e^t/4\rfloor$ in
\eqref{eq:122} gives the required lower bound also in this case.

\subsection{Converse and the role of covariance}

For the same input $\rho=I_A/|A|$, we have $\omega^\rho_R=I_R/|A|$.
Covariance makes $J_{\N}$ invariant under $\overline U_g\otimes V_g$
in the defining Choi basis. In the Matthews--Wehner program
\eqref{eq:9}, average a feasible pair $(\tau,F)$ over an independent
group element at each site, acting by $\overline U_g$ on the reference
and $V_g$ on the output. This preserves feasibility and the objective.
Irreducibility and Schur's lemma give $\tau=I_{R^n}/|A|^n$ after
averaging. Setting $T=|A|^n F$ gives
\begin{equation}\label{eq:130}
 p_{\mathrm{MW}}(n,M)
 =\max_{0\le T\le I}\left\{
 \Tr(\omega^\rho_{RB})^{\otimes n}T
 \,:\, |A|^{-n}\Tr_{R^n}T\le I_{B^n}/M\right\}.
\end{equation}
Restricting $B$ to the support of $\omega^\rho_B$ has no effect on this
maximum since tests may be extended by zero.

Every feasible test satisfies
$\Tr[(\omega^\rho_R\otimes\omega^\rho_B)^{\otimes n}T]\le1/M$.
Splitting the spectral sum at $t$ gives
\begin{equation}\label{eq:131}
 p_{\mathrm{MW}}(n,M)\le\Pr\{X_n\ge t\}+e^t/M.
\end{equation}
For $V(\rho,\N)>0$, choose
$t=nI(\rho,\N)+\sqrt{nV(\rho,\N)}\,\Phi^{-1}(\varepsilon)+c$.
If $\Delta>0$, take $M=e^t\sqrt n$. By Berry--Esseen, for a
sufficiently large fixed $c$ the right-hand side is strictly less
than $1-\varepsilon$ for all large $n$.

When $\Delta=0$, the operator constraint in \eqref{eq:130} gives an
exact expression at every blocklength,
\begin{equation}\label{eq:132}
 p_{\mathrm{MW}}(n,M)=\mathbb E\min\{1,e^{X_n}/M\}.
\end{equation}
In fact, the effects $E_x^{(n)}$ are mutually orthogonal projections and
\begin{equation}\label{eq:133}
 |A|^{-n}\Tr_{R^n}P_x^{(n)}=e^{-x}E_x^{(n)},\qquad
 P_x^{(n)}\le I_{R^n}\otimes E_x^{(n)}.
\end{equation}
The second relation follows from the support of the partial trace.
Both projections commute with
$(\omega^\rho_R\otimes\omega^\rho_B)^{\otimes n}$, so
\begin{equation}\label{eq:134}
\begin{aligned}
 \Tr(\omega^\rho_{RB})^{\otimes n}P_x^{(n)}T
 &\le e^x\Tr\bigl[\bigl((\omega^\rho_R)^{\otimes n}
      \otimes(\omega^\rho_B)^{\otimes n}E_x^{(n)}\bigr)T\bigr]\\
 &\le(e^x/M)\Pr\{X_n=x\}.
\end{aligned}
\end{equation}
The left-hand side is also at most $\Pr\{X_n=x\}$. Summing proves the
upper bound in \eqref{eq:132}. Equality follows by taking
$T=\sum_x\min\{1,e^x/M\}P_x^{(n)}$ in \eqref{eq:130}.

If $V(\rho,\N)>0$, take $M=e^t$ with $t$ as above. The contribution of
$X_n<\ln M$ to \eqref{eq:132} is $O(n^{-1/2})$, uniformly in $M$, by
summing the bound in Lemma~\ref{res:10.3} over the intervals
$[\ln M-j-1,\ln M-j)$ with weights $e^{-j}$ for $j\ge0$. Again a
sufficiently large fixed $c$ makes the success probability strictly
less than $1-\varepsilon$ for all large $n$. If $V(\rho,\N)=0$,
\eqref{eq:132} gives $M\le e^{nI(\rho,\N)}/(1-\varepsilon)$ at the
prescribed error.

By monotonicity in $M$ and the ordering in \eqref{eq:10}, these
converses match the direct part up to $O(1)$. Comparing the
coefficients of $n$ and $\sqrt n$ with Theorem~\ref{res:1.2} at fixed
errors on either side of $1/2$ gives $\Cea(\N)=I(\rho,\N)$ and
$V_-=V_+=V(\rho,\N)$. This proves Theorem~\ref{res:10.1}.\qed

\subsection{Examples}

\paragraph{Irreducible input and output representations.}
When the output representation is also irreducible,
$\omega^\rho_B=I_B/|B|$. Each $P_\ell$ is invariant under
$\overline U_g\otimes V_g$, so Schur's lemma gives $E_\ell=p_\ell I_B$.
Hence $X,Y$ are independent and $\Delta=V_\varepsilon$. The logarithmic
term is $\tfrac12\ln n$ whenever $V_\varepsilon>0$. For example, let
$\N(Z)=\sum_j a_j U_j ZU_j^\dagger$ be a random Weyl channel with
Weyl operators $U_j$ on $A$ and probabilities $a_j$. The group
generated by the Weyl operators acts irreducibly on both sides. The
normalized Choi state is diagonal in an orthonormal maximally entangled
basis with eigenvalues $a_j$. Thus $X$ takes the value
$\ln(|A|^2a_j)$ with probability $a_j$ for each $j$ with $a_j>0$. The variance
is positive precisely when the nonzero probabilities are not all equal.

\paragraph{Quantum erasure channels.}
Let $\N(Z)=(1-p)Z\oplus p(\Tr Z)|e\rangle\langle e|$ with $0<p<1$
and $|A|\ge2$. The channel is covariant under $U\mapsto U\oplus1$.
The normalized Choi state is the direct sum of a maximally entangled
state with weight $1-p$ and $(I_R/|A|)\otimes|e\rangle\langle e|$ with
weight $p$. The log-likelihood ratios $2\ln|A|$ and $0$ have output
effects equal to the projections onto the transmitted and erased
subspaces, respectively. Thus $\Delta=0$ even though
$V_\varepsilon=4p(1-p)(\ln|A|)^2>0$, and
\begin{equation}\label{eq:135}
 \ln\Mea(n,\varepsilon)
 =2n(1-p)\ln|A|+2\ln|A|\sqrt{np(1-p)}\,\Phi^{-1}(\varepsilon)+O(1).
\end{equation}

\Needspace{7\baselineskip}
\section{Discussion}\label{sec:11}

We have established the second-order expansion of the entanglement-assisted
classical capacity for every finite-dimensional memoryless quantum channel.
Theorem~\ref{res:1.2} also determines the coefficient of $n^{1/3}$.
The coefficient of $\ln n$ can depend on both the channel and the error
probability. The following table summarizes the results of
Sections~\ref{sec:8}--\ref{sec:10}. An entry $a$ means that the
$O(\ln n)$ remainder in \eqref{eq:4} is $a\ln n+O(1)$. Thus $0$ denotes
a bounded remainder. A dash indicates that the stated condition alone
does not determine the coefficient. The same entries apply to
$\ln M_{\mathrm{ns}}^*(n,\varepsilon)$ and $\ln M_{\mathrm{MW}}^*(n,\varepsilon)$.

\begin{center}
\small
\renewcommand{\arraystretch}{1.18}
\begin{tabular*}{\linewidth}{@{\extracolsep{\fill}}lccc@{}}
\toprule
 &\multicolumn{3}{c}{\textbf{Coefficient of $\ln n$}}\\
\cmidrule(l){2-4}
\textbf{Channel or condition}&$\varepsilon<1/2$&$\varepsilon=1/2$&$\varepsilon>1/2$\\
\midrule
$V_-=0$ (Proposition~\ref{res:8.1})&$0$&---&---\\
$v_i=0$ for every active block (Proposition~\ref{res:8.1})&$0$&$0$&$0$\\
Exotic channels (Theorem~\ref{res:9.1})&$0$&$\tfrac14$&$\tfrac13$\\
Flagged qubit channel (Proposition~\ref{res:9.2})&$0$&$\tfrac14$&$\tfrac13$\\
Covariant channels in Theorem~\ref{res:10.1} with $\Delta=0$&$0$&$0$&$0$\\
Covariant channels in Theorem~\ref{res:10.1} with $\Delta>0$&$\tfrac12$&$\tfrac12$&$\tfrac12$\\
\bottomrule
\end{tabular*}
\end{center}

For a fixed exotic channel, the dispersion vanishes for every $\varepsilon$,
yet the logarithmic coefficient takes three different values. In particular,
for $\varepsilon>1/2$, the term $\tfrac13\ln n$ appears in addition to
$\Gamma_\varepsilon n^{1/3}$. For the covariant channels in
Theorem~\ref{res:10.1}, the coefficient is independent of $\varepsilon$.
It vanishes if a measurement on the output alone determines the information
density exactly and equals $\tfrac12$ otherwise. The erasure channel
in~\eqref{eq:135}, for example, has positive dispersion and a bounded
remainder.

Section~\ref{sec:7} evaluates the block-diagonal maximum in \eqref{eq:3}
up to $O(1)$. The logarithmic loss in the general proof arises when we
compare the spectral quantile with the operational quantities and when we
replace the marginal states by universal states. The sequential decoder in
Section~\ref{sec:10} uses a decomposition into positive operators associated
with the spectral projections of the information density. This argument
does not extend directly to noncommuting states. It remains open whether
the remainder in \eqref{eq:4} always has the form $a\ln n+O(1)$ and, if
so, how to determine $a$ from the channel and the error probability.

\Needspace{9\baselineskip}
\phantomsection
\section*{Acknowledgment}
\addcontentsline{toc}{section}{Acknowledgment}
K.F. and Z.S. are supported in part by the National Natural Science
Foundation of China (Grants No. 92470113 and 12404569), the Shenzhen
Science and Technology Program (Grants No. QNXMB20250701091826036 and
JCYJ20240813113519025), the Shenzhen Fundamental Research Program
(Grant No. JCYJ20241202124023031), the General R\&D Projects of 1+1+1
CUHK-CUHK(SZ)-GDST Joint Collaboration Fund (Grant No. GRDP2025-022),
the Guangdong Provincial Quantum Science Strategic Initiative
(Grant No. GDZX2503001), and the University Development Fund
(Grant No. UDF01003565).

OpenAI GPT-6.3 Astra played the primary role in developing the proofs of
the main results and assisted in drafting and refining the manuscript.
The authors take full responsibility for the results.

\appendix
\Needspace{7\baselineskip}
\section{From codes to spectral tails}\label{sec:A}

We prove \eqref{eq:15} for the channel subspace of Section~\ref{sec:3}.
The converse turns a code into a binary test with a controlled probability
of false acceptance. For the direct bound we construct a test from the
same spectral law and apply a one-shot coding bound.

\subsection{No-signalling assistance and the semidefinite program}\label{sec:A.1}

We give the reduction in~\cite{WXD18} using the variables of \eqref{eq:9}.
A no-signalling code with message $m$ and decoded message $\hat m$ consists
of completely positive maps $\mathcal L_{\hat m\mid m}$ from $B^n$ to
$A^n$. For each $m$, their sum over $\hat m$ is trace preserving. Identify
$A^n$ with $R^n$ in the bases of \eqref{eq:6}. With the output factor
first, the transpose of the Choi matrix of each map is
\begin{equation}
 F_{\hat m\mid m}:=
 \left(\sum_{k,l}\mathcal L_{\hat m\mid m}(\ket{k}\bra{l})
          \otimes\ket{k}\bra{l}\right)^{\mathrm T}.
 \label{eq:136}
\end{equation}
In these variables the two no-signalling conditions are
\begin{equation}
 \sum_{\hat m}F_{\hat m\mid m}=\tau_m\otimes I_{B^n},\qquad
 \Tr_{R^n}F_{\hat m\mid m}\ \text{is independent of }m,
 \label{eq:137}
\end{equation}
where $\tau_m\in\cD(R^n)$. The first condition says that the encoder's
output $\tau_m^{\mathrm T}$ is independent of the decoder's input.
The second says that the decoder's marginal is independent of the
message. An entanglement-assisted encoder and decoder satisfy both
conditions by locality, which gives $p_{\mathrm{ea}}(n,M)\le
p_{\mathrm{ns}}(n,M)$.

Connecting the two quantum registers through $\N^{\otimes n}$ gives
\begin{equation}
 \Pr\{\hat m\mid m\}
 =\sum_{i,j,k,l}\bra{k}\N^{\otimes n}(\ket{i}\bra{j})\ket{l}\,
   \bra{i}\mathcal L_{\hat m\mid m}(\ket{k}\bra{l})\ket{j}
 =\Tr J_{\N}^{\otimes n}F_{\hat m\mid m}.
 \label{eq:138}
\end{equation}
The sum contracts the input and output matrix units of the channel.
Averaging over simultaneous permutations of the message labels
preserves average success and makes $\tau_m=\tau$ independent of $m$.
For $M>1$, all diagonal blocks $F_{m\mid m}$ then equal a common $F$,
and all other blocks equal $(\tau\otimes I_{B^n}-F)/(M-1)$.
Positivity and \eqref{eq:137} give
\begin{equation}
 0\le F\le\tau\otimes I_{B^n},\qquad \Tr_{R^n}F=I_{B^n}/M.
 \label{eq:139}
\end{equation}
Conversely, these constraints give positive blocks satisfying
\eqref{eq:137} by the same formulas. The success probability is
$\Tr J_{\N}^{\otimes n}F$. For $M=1$ the only block is
$F=\tau\otimes I_{B^n}$ and success is certain. Thus replacing
the last inequality in \eqref{eq:9} by equality gives
$p_{\mathrm{ns}}(n,M)$ and proves \eqref{eq:10}.

\subsection{A spectral law and a testing inequality}\label{sec:A.2}

Let $\Psi$ be a pure state on $R^nB^nE^n$ and $\zeta$ a state on $B^n$
with $\supp\Psi_{B^n}\subseteq\supp\zeta$. To compare $\Psi_{R^nB^n}$
with $\Psi_{R^n}\otimes\zeta$, define
\begin{equation}
 L_n^\zeta(\Psi):=-\ln\Psi_{R^n}-\ln\zeta+\ln\Psi_{E^n}.
 \label{eq:140}
\end{equation}
Taking $\zeta=\Psi_{B^n}$ recovers $L_n(\Psi)$, while
Section~\ref{sec:8} uses a fixed product state for $\zeta$.
Write $\ket{\Psi}=\sum_{i:p_i>0}\sqrt{p_i}\ket{u_i}_{R^nB^n}
\ket{e_i}_{E^n}$ in Schmidt form and let $(b_j)_j$ be a product
eigenbasis of $\Psi_{R^n}\otimes\zeta$ with eigenvalues $q_j$.
Measuring $E^n$ in the Schmidt basis selects $\ket{u_i}$ with
probability $p_i$. Measuring the remaining two factors in their
eigenbases gives the Nussbaum--Szko{\l}a distribution~\cite{NS09},
\begin{equation}
 L_n^\zeta(\Psi)=\ln p_i-\ln q_j
 \quad\text{with probability}\quad p_i|\langle u_i\mid b_j\rangle|^2 .
 \label{eq:141}
\end{equation}
Outcomes with $q_j=0$ have zero weight by the support inclusion.
This representation of the spectral law requires no access to the
environment in the coding protocol.

For any effect $0\le T\le I$, threshold $a\in\mathbb R$ and $s>0$,
the spectral estimate in~\cite{DPR16} follows from
\begin{equation}
\begin{aligned}
 &\Tr[\Psi_{R^nB^n}(I-T)]+e^a\Tr[(\Psi_{R^n}\otimes\zeta)T]\\
 &\quad\ge\sum_{i,j}\left(p_i|\bra{u_i}(I-T)\ket{b_j}|^2
                   +e^a q_j|\bra{u_i}T\ket{b_j}|^2\right)\\
 &\quad\ge\sum_{i,j}\frac{p_i e^a q_j}{p_i+e^a q_j}
                    |\langle u_i\mid b_j\rangle|^2
 \ \ge\ \frac{\Pr_\Psi\{L_n^\zeta(\Psi)\le a-s\}}{1+e^{-s}} .
\end{aligned}
 \label{eq:142}
\end{equation}
The first inequality uses $(I-T)^2\le I-T$ and $T^2\le T$, keeping
only indices with $p_i>0$. The second follows from weighted
Cauchy--Schwarz, and the last restricts the sum to $p_i\le e^{a-s}q_j$.
In particular,
\begin{equation}
 \Tr[\Psi_{R^nB^n}T]-e^a\Tr[(\Psi_{R^n}\otimes\zeta)T]
 \le\Pr_\Psi\{L_n^\zeta(\Psi)>a-s\}+e^{-s}.
 \label{eq:143}
\end{equation}

\subsection{The converse bound}\label{sec:A.3}

Take a feasible pair $(\tau,F)$ in \eqref{eq:9} and average over
simultaneous permutations of the $n$ copies of $R$ and $B$. This
preserves feasibility and the objective by permutation invariance of
$J_{\N}^{\otimes n}$. For the averaged pair put
\begin{equation}
 \ket{\Psi}=(\sqrt{\tau}\otimes U^{\otimes n})\ket{\Gamma}^{\otimes n},
 \qquad T=(\tau^{-1/2}\otimes I)F(\tau^{-1/2}\otimes I).
 \label{eq:144}
\end{equation}
The inverse acts on the support. Since $\sqrt{\tau}$ commutes with
every permutation of $R^n$, we have
$\Psi\in\mathbb S(\operatorname{Sym}^n(\mathcal S))$. The constraint
$0\le F\le\tau\otimes I$ gives $0\le T\le I$ and
$F=(\sqrt{\tau}\otimes I)T(\sqrt{\tau}\otimes I)$. Hence
\begin{equation}
 \Tr[\Psi_{R^nB^n}T]=\Tr J_{\N}^{\otimes n}F,\qquad
 \Tr[(\Psi_{R^n}\otimes\Psi_{B^n})T]
 =\Tr[(\Tr_{R^n}F)\Psi_{B^n}]\le M^{-1}.
 \label{eq:145}
\end{equation}
Taking $\zeta=\Psi_{B^n}$ and $a=\ln M-s$ in \eqref{eq:143}
bounds the objective by $A_n(\ln M-2s)+2e^{-s}$. Maximizing gives
the converse in \eqref{eq:15} for all real $M\ge1$.

\subsection{The direct coding bound}\label{sec:A.4}

We combine the spectral construction in~\cite{Li14,DPR16} with
the one-shot bound for position-based coding~\cite{QWW18,Cheng23}.
Fix a unit vector $\Psi\in\mathcal S^{\otimes n}$ and set
$\zeta=\Psi_{B^n}$ in \eqref{eq:140}.

\paragraph{A binary test.}
Order the positive eigenvalues $p_i$ of $\Psi_{R^nB^n}$ increasingly,
with eigenvectors $u_i$ as in \eqref{eq:141}. For $a\in\mathbb R$ let
$P_i=\mathbf 1_{[0,e^{-a}p_i]}(\Psi_{R^n}\otimes\Psi_{B^n})$ and let
$T$ be the projection onto the span of the vectors $P_i u_i$. Then
\begin{equation}
 \alpha:=\Tr[\Psi_{R^nB^n}(I-T)]\le\Pr_\Psi\{L_n(\Psi)<a\},\qquad
 \beta:=\Tr[(\Psi_{R^n}\otimes\Psi_{B^n})T]\le e^{-a}.
 \label{eq:146}
\end{equation}
Indeed, $\|Tu_i\|\ge\|P_i u_i\|$ since $P_i u_i$ belongs to the range
of $T$. Summing with weights $p_i$ and using \eqref{eq:141} proves the
first bound. The ranges of $P_i$ are nested in the chosen order.
Gram--Schmidt orthogonalization therefore adds at most one new unit
vector at step $i$, lying in $\ran P_i$. Its contribution to $\beta$
is at most $e^{-a}p_i$. Summing proves the second bound.

\paragraph{From the test to a code.}
Apply the one-shot entanglement-assisted coding bound
\cite[Theorem~2]{Cheng23} to $\N^{\otimes n}$ with pure input
$(I_{R^n}\otimes(U^\dagger)^{\otimes n})\ket{\Psi}$.
By the variational formula for the minimum weighted error of a binary
test, there is a code of size $M$ whose average error probability satisfies
\begin{equation}
 \begin{aligned}
 P_{\mathrm{err}}
 &\le \min_{0\le Q\le I}
  \left\{\Tr[\Psi_{R^nB^n}(I-Q)]
       +(M-1)\Tr[(\Psi_{R^n}\otimes\Psi_{B^n})Q]\right\}\\
 &\le \alpha+(M-1)\beta\\
 &\le \Pr_\Psi\{L_n(\Psi)<\ln M+2s\}+e^{-2s}.
 \end{aligned}
 \label{eq:147}
\end{equation}
The second inequality uses $Q=T$, and the last follows from
\eqref{eq:146} with $a=\ln M+2s$. Taking the supremum of the resulting
success bound over symmetric $\Psi$ gives
$p_{\mathrm{ea}}(n,M)\ge A_n(\ln M+2s)-e^{-2s}$, which implies the direct
bound in \eqref{eq:15}.\qed

\clearpage
\phantomsection

\addcontentsline{toc}{section}{References}
\begingroup
\small
\begin{thebibliography}{Cheng23}
\setlength{\itemsep}{4pt plus 1pt minus .5pt}
\setlength{\parsep}{0pt}

\bibitem[AW13]{AW13}
Y.~Altu\u{g} and A.~B. Wagner.
The third-order term in the normal approximation for singular channels.
\arxiv{1309.5126}, 2013.

\bibitem[BSST02]{BSST02}
C.~H. Bennett, P.~W. Shor, J.~A. Smolin, and A.~V. Thapliyal.
Entanglement-assisted capacity of a quantum channel and the reverse
Shannon theorem.
\emph{IEEE Transactions on Information Theory}, 48(10):2637--2655, 2002.
\arxiv{quant-ph/0106052}.

\bibitem[Cheng23]{Cheng23}
H.-C. Cheng.
Simple and tighter derivation of achievability for classical communication
over quantum channels.
\emph{PRX Quantum}, 4:040330, 2023. \arxiv{2208.02132}.

\bibitem[DPR16]{DPR16}
N.~Datta, Y.~Pautrat, and C.~Rouz\'e.
Second-order asymptotics for quantum hypothesis testing in settings
beyond i.i.d. --- quantum lattice systems and more.
\emph{Journal of Mathematical Physics}, 57(6):062207, 2016. \arxiv{1510.04682}.

\bibitem[DTW16]{DTW16}
N.~Datta, M.~Tomamichel, and M.~M. Wilde.
On the second-order asymptotics for entanglement-assisted communication.
\emph{Quantum Information Processing}, 15(6):2569--2591, 2016.
\arxiv{1405.1797}.

\bibitem[Gao15]{Gao15}
J.~Gao. Quantum union bounds for sequential projective measurements.
\emph{Physical Review A}, 92:052331, 2015. \arxiv{1410.5688}.

\bibitem[Hof52]{Hof52}
A.~J. Hoffman. On approximate solutions of systems of linear inequalities.
\emph{Journal of Research of the National Bureau of Standards},
49:263--265, 1952.

\bibitem[Li14]{Li14}
K.~Li. Second-order asymptotics for quantum hypothesis testing.
\emph{The Annals of Statistics}, 42(1):171--189, 2014. \arxiv{1208.1400}.

\bibitem[MW14]{MW14}
W.~Matthews and S.~Wehner. Finite blocklength converse bounds for
quantum channels.
\emph{IEEE Transactions on Information Theory}, 60(11):7317--7329, 2014.
\arxiv{1210.4722}.

\bibitem[NS09]{NS09}
M.~Nussbaum and A.~Szko{\l}a.
The Chernoff lower bound for symmetric quantum hypothesis testing.
\emph{The Annals of Statistics}, 37(2):1040--1057, 2009.
\href{https://doi.org/10.1214/08-AOS593}{doi:10.1214/08-AOS593}.

\bibitem[OB25]{OB25}
A.~Oufkir and M.~Berta. Quantum channel coding: Approximation algorithms
and strong converse exponents. \emph{Quantum}, 9:1877, 2025.
\arxiv{2410.21124}.

\bibitem[OV21]{OV21}
R.~O'Donnell and R.~Venkateswaran.
The quantum union bound made easy. \arxiv{2103.07827}, 2021.

\bibitem[Pol10]{Pol10}
Y.~Polyanskiy.
\emph{\href{https://people.lids.mit.edu/yp/homepage/data/thesis.pdf}{Channel
Coding: Non-Asymptotic Fundamental Limits}}.
Ph.D. thesis, Princeton University, 2010.

\bibitem[PPV10]{PPV10}
Y.~Polyanskiy, H.~V. Poor, and S.~Verd\'u.
Channel coding rate in the finite blocklength regime.
\emph{IEEE Transactions on Information Theory}, 56(5):2307--2359, 2010.

\bibitem[QWW18]{QWW18}
H.~Qi, Q.~Wang, and M.~M. Wilde.
Applications of position-based coding to classical communication over
quantum channels.
\emph{Journal of Physics A: Mathematical and Theoretical},
51(44):444002, 2018. \arxiv{1704.01361}.

\bibitem[TT13]{TT13}
M.~Tomamichel and V.~Y.~F. Tan.
A tight upper bound for the third-order asymptotics for most discrete
memoryless channels.
\emph{IEEE Transactions on Information Theory}, 59(11):7041--7051, 2013.
\arxiv{1212.3689}.

\bibitem[WXD18]{WXD18}
X.~Wang, W.~Xie, and R.~Duan.
Semidefinite programming strong converse bounds for classical capacity.
\emph{IEEE Transactions on Information Theory}, 64(1):640--653, 2018.
\arxiv{1610.06381}.

\end{thebibliography}
\endgroup
\end{document}